\newif\ifcameraready
\camerareadytrue

\documentclass[camera,letterpaper,nomarginnotes,nonarrowgutter]{jpaper}
\usepackage[bookmarks=true,breaklinks=true,colorlinks,linkcolor=black,citecolor=NavyBlue,urlcolor=blue]{hyperref}

\usepackage{algorithmic}
\usepackage{graphicx}
\usepackage{textcomp}
\usepackage[dvipsnames]{xcolor}

\usepackage{balance}
\usepackage{pifont}
\usepackage{booktabs}
\usepackage{setspace}
\usepackage{subcaption}
\usepackage{tikz}
\usepackage{multirow}
\usepackage{enumitem}
\usepackage{titlesec}
\usepackage{fancyhdr}
\usetikzlibrary{calc}
\usepackage{url}
\usepackage{xurl} %
\usepackage[sort,compress]{cite}

\usepackage{amsmath,amssymb,amsfonts}
\usepackage[normalem]{ulem}
\usepackage{mathtools}
\usepackage{tabularray}
\usepackage{soul}

\newcommand\PUMPrimitivesCites{~\cite{angizi2019graphide,besta2021sisa,bostanci2022dr,deng2018dracc,ferreira2022pluto,gao2019computedram,gao2022frac,hajinazarsimdram,kim2019d,kim2018dram,li2017drisa,li2018scope,olgun2021quactrng,olgun2022pidram,olgun2023dram,oliveira2022accelerating,seshadri.bookchapter17,seshadri2013rowclone,seshadri2015fast,seshadri2016buddy,seshadri2016processing,seshadri2017ambit,seshadri2018rowclone,seshadri2019dram,xin2020elp2im,missingnot,mimdramextended}}
\newcommand\PUMRowCopyCites{~\cite{seshadri2013rowclone,gao2019computedram,olgun2022pidram,yuksel2024simultaneous}}
\newcommand\PUMBooleanCites{~\cite{li2017drisa,seshadri2017ambit,xin2020elp2im,seshadri2015fast}}
\newcommand\PUMArithmeticCites{~\cite{hajinazarsimdram,deng2018dracc,angizi2019graphide,li2018scope,peng2023chopper,mimdramextended,li2017drisa,zhou2022transpim,ali2019memory,park2024attacc,ferreira2022pluto,deng2019lacc,angizi2019redram,shin2024processing}}

\newcommand\drampum{\cite{angizi2019graphide,besta2021sisa,bostanci2022dr,deng2018dracc,ferreira2022pluto,gao2019computedram,li2017drisa,li2018scope,olgun2021quactrng,olgun2022pidram,seshadri.bookchapter17,seshadri2013rowclone,seshadri2015fast,seshadri2016buddy,seshadri2016processing,seshadri2017ambit,seshadri2018rowclone,seshadri2019dram,xin2020elp2im,missingnot,mimdramextended,ali2019memory,deng2019lacc,ferreira2021pluto,hajinazarsimdram,jahshan2024majork,mutlu2024memory,olgun2025dram,oliveira2025proteus,orosa2021codic,peng2023chopper,seshadri.thesis16,soysal2025mars,tokuda2026pudghost,wu2022dram,yavits2023drama,yuksel2024simultaneous,yuksel2025pudhammer,tokuda2026clutch}\xspace}

\newcommand\drampumbackground{\cite{hassan2019crow,ghose.sigmetrics20,ghose2018your,kim2016ramulator,seshadri2019dram,kim2012case,zhang2014half,hassan2016chargecache,lee2013tiered,seshadri2017ambit,chang2017understanding,chang2017understandingphd,chang.sigmetrics2016,chang2014improving,chang2016low,lee2015adaptive,lee2016reducing,lee2016reducingthesis,lee2015decoupled,liu2013experimental,liu2012raidr,seshadri2015gather,ipek2008self,lee2016simultaneous,dennard1968dram,keeth2007dram,mineshphd,hasanphd,o2021energy,angizi2019graphide,besta2021sisa,bostanci2022dr,deng2018dracc,ferreira2022pluto,gao2019computedram,li2017drisa,li2018scope,olgun2021quactrng,olgun2022pidram,seshadri.bookchapter17,seshadri2013rowclone,seshadri2015fast,seshadri2016buddy,seshadri2016processing,seshadri2018rowclone,xin2020elp2im}}
\newcommand\pimCites{\cite{ghose.ibmjrd19,mutlu2020modern,deoliveira2021IEEE,pim-book,mutlu2019processing,mutlu2019enabling,mutlu2015research,mutlu2013memory,loh2013processing,Near-Data,stone1970logic,Miss_Mem_Wall_1996,Kautz1969,mutlu2025memory,mutlu2024memory}\xspace}
\newcommand\pnmCites{\cite{farmahini2015nda,babarinsa2015jafar,devaux2019true,ghiasi2022genstore,gomez2021benchmarkingcut,gomezluna2021benchmarking,gomez2022benchmarking,syncron,singh2020nero,skhynixpim,ke2021near,giannoula2022sparsep,shin2018mcdram,cho2020mcdram,denzler2021casper,asghari2016chameleon,IRAM_Micro_1997,C_RAM_1999,CASES_MVX,Xi_2015,sun2021abc,matam2019graphssd,gokhale1995processing,hall1999mapping,MEMSYS_MVX,lockerman2020livia,ahn2015scalable,nai2017graphpim,boroumand2018google,lazypim,top-pim,gao2016hrl,kim2018grim,drumond2017mondrian,RVU,NIM,PEI,gao2017tetris,Kim2016,gu2016leveraging,boroumand2019conda,hsieh2016transparent,cali2020genasm,NDC_ISPASS_2014,pattnaik2016scheduling,akin2015data,hsieh2016accelerating,lee2015bssync,boroumand2021mitigating,boroumand2021google,boroumand2022polynesia,boroumand2021polynesia,amiraliphd,besta2021sisa,fernandez2020natsa,singh2019napel,kwon202125,lee2021hardware,niu2022184qps,Sparse_MM_LiM,azarkhish2016logic,azarkhish2018neurostream,guo20143d,de2018design,akin2014hamlet,huang2020heterogeneous,dai2018graphh,liu2018processing,tsai:micro:2018:ams,gu2020ipim,DRAMA_CAL_2014,Asghari-Moghaddam_2016,huang2019active,kersey2017lightweight,li2019pims,boroumand2017lazypim,zhuo2019graphq,zhang2018graphp,lim2017triple,smc_sim,HIVE,jang2019charon,IBM_ActiveCube,hadidi2017cairo,santos2018processing,yang2026dcc,zhao2026cosm,barkhordar2025alpha,giannoula2024pygim,he2025papi,gu2025pim,rhyner2024pim,10.1093/bioinformatics/btae631,Chi2016,gao2015practical,hashemi2016accelerating,hashemi2016continuous,hassan2015near,liu2017concurrent,herruzo2021enabling,asgarifafnir,upmem2018,Near-Data,jacob2016compiling,lloyd2015memory,nair2015evolution,lenjani2020fulcrum,loh2013processing,acm,hadidi2017demystifying,gu2020dlux,asgari2020mahasim,baskaran2020decentralized,ahmed2019compiler,nearmemoryPact17,min2019neuralhmc,zhou2022flexidram,he2020newton,pugsley2014comparing,devic2022pim,subramaniyan2017parallel,IRAM_WML_1997,NMP_2005,ke2019recnmp,kim2017heterogeneous,zhao2024pim,gu.isca16,kim.sc17,morad.taco15,gomez2022machine,fernandez2022exploiting,oliveira2022heterogeneous,lloyd2018dse,gokhale2015rearr,rodrigues2016scattergather,lloyd2017keyvalue,landgraf2021combining,kim2021aquabolt,lee2022improving,siddique2024architectural,jaiyeoba2023acts,lenjani2022pulley,lenjani2021supporting,zhou2021ultra,sadredini2021sunder,mosanu2022pimulator,singh2021fpga,singh2021accelerating,dai2022dimmining,gomez2023evaluating,gupta2023evaluating,oliveira2023dappa,park2024attacc,seo2024ianus,li2024pim,lopes2024pim,leepresto2024,baekpsyncpim2024,wangndsearch2024,liuisca2024,yueisca2024,tianndpbridge2024,ghiasimegis2024,li2024stream,schwedock2024leviathan,lee2024pim,huo2024pifs,lowOverheadCXL,mahapatra2024storage,heo2024neupims}\xspace}
\newcommand\pumCites{\cite{Chi2016,Shafiee2016,seshadri2017ambit,seshadri2019dram,li2017drisa,seshadri2013rowclone,seshadri2016processing,deng2018dracc,xin2020elp2im,song2018graphr,song2017pipelayer,gao2019computedram,eckert2018neural,aga2017compute,dualitycache,besta2021sisa,seshadri2016buddy,seshadri.bookchapter17,seshadri2018rowclone,seshadri2015fast,li2016pinatubo,ferreira2021pluto,ferreira2022pluto,imani2019floatpim,he2020sparse,flashcosmos,truong2022adapting,truong2021racer,olgun2021quactrng,kim2019d,kim2018dram,bostanci2022dr,olgun2022pidram,ali2019memory,angizi2019graphide,li2018scope,subramaniyan2017parallel,zha2020hyper,fujiki2018memory,orosa2021codic,sharad2013ultra,rezaei2020nom,chang2016low,chang2017understandingphd,hajinazarsimdram,gao2021parabit,lee20223d,si2019dual,simon2020blade,nag2019gencache,wang2019bit,wang2023infinity,deng2019lacc,peng2023chopper,mimdramextended,missingnot,yuksel2024simultaneous,yavits2021giraf,seshadri.thesis16,choi2020flash,han2019novel,merrikh2017high,wang2018three,lue2019optimal,kim2021behemoth,wang2022memcore,han2021flash,kang2021s,lee2020neuromorphic,al2020towards,kang.icassp14,kim2021colonnade,jiang2020c3sram,jeloka201628,kang2015energy,imani2020dual,sutradhar2021look,sutradhar2020ppim,shahroodi2023swordfish,yavits2023drama,jahshan2024majork,khalifa2023clapim,garzon2022aida,hanhan2022edam,morad2016resistive,wu2022dram,sadredini2020flexamata,sadredini2019eap,angstadt2018aspen,wang2016sequential,wang2015association,angizi2018pima,angizi2018cmp,angizi2019dna,levy.microelec14,magic_2014,kvatinsky.iccd11,kvatinsky.tvlsi14,gaillardon2016plim,bhattacharjee2017revamp,hamdioui2015memristor,xie2015fast,hamdioui2017myth,yu2018memristive,xi2020memory,zheng2016tcam,ma20232,slesazeck20192tnc,wang20211t2c,tokuda2026pudghost,olgun2025dram,oliveira2025proteus,soysal2025mars,mutlu2024memory,yuksel2025pudhammer,tokuda2026clutch}\xspace}
\newcommand\drambackgroundCites{\cite{hassan2019crow,ghose.sigmetrics20,ghose2018your,kim2016ramulator,seshadri2019dram,kim2012case,zhang2014half,hassan2016chargecache,lee2013tiered,seshadri2017ambit,chang2017understanding,chang2017understandingphd,chang.sigmetrics2016,chang2014improving,chang2016low,lee2015adaptive,lee2016reducing,lee2016reducingthesis,lee2015decoupled,liu2013experimental,liu2012raidr,seshadri2013rowclone,seshadri2015gather,ipek2008self,lee2016simultaneous,dennard1968dram,keeth2007dram,mineshphd,hasanphd,o2021energy}\xspace}

\usepackage{xspace}
\usepackage{color}
\usepackage{listings}
\usepackage{xcolor}
\usepackage[most]{tcolorbox}

\newtcolorbox{observationbox}[1][]{%
  colback=gray!8,
  colframe=black,
  fonttitle=\bfseries,
  title={Observation},
  sharp corners,
  boxrule=0.6pt,
  left=4pt, right=4pt, top=2pt, bottom=2pt,
  #1
}

\definecolor{darkspringgreen}{rgb}{0.09, 0.45, 0.27}
\definecolor{denim}{rgb}{0.08, 0.38, 0.74}
\definecolor{darkolivegreen}{rgb}{0.33, 0.42, 0.18}
\definecolor{tangerine}{rgb}{0.95, 0.52, 0.0}
\definecolor{mahogany}{rgb}{0.75, 0.25, 0.0}

\definecolor{seagreen}{rgb}{0.18, 0.55, 0.34}

\newcommand{\sect}[1]{{\S#1}\xspace} %
\newcommand{\head}[1]{{\noindent\textbf{#1.}\xspace}} %
\newcommand{\fig}[1]{{Fig.~#1}\xspace} %
\newcommand{\inum}[1]{(\textit{#1})\xspace}

\newcommand{\cmark}{\textcolor{green}{\ensuremath{\checkmark}}}
\newcommand{\xmark}{\textcolor{red}{\ensuremath{\times}}}

\usepackage{tikz}
\newcommand{\circlednumber}[1]{\tikz[baseline=(char.base)]{
           \node[shape=circle,draw,inner sep=0pt,fill=black, text=white] (char) {#1};}}

\newcommand{\squishlist}{
 \begin{list}{$\circ$}
  { \setlength{\itemsep}{0pt}
     \setlength{\parsep}{0pt}
     \setlength{\topsep}{3pt}
     \setlength{\partopsep}{0pt}
     \setlength{\leftmargin}{1em}
     \setlength{\labelwidth}{1em}
     \setlength{\labelsep}{0.5em} } }

\newcommand{\squishend}{
  \end{list}  }

\definecolor{denim}{rgb}{0.08, 0.38, 0.74}

\usepackage{listings}
\usepackage{xcolor}
\usepackage[T1]{fontenc} %
\usepackage{zi4} %
\usepackage{caption} %
\usepackage{float} %

\lstdefinestyle{custompseudocode}{
  belowcaptionskip=1\baselineskip,
  breaklines=true,
  xleftmargin=\parindent,
  language=Python,
  showstringspaces=false,
  basicstyle=\small\ttfamily,
  keywordstyle=\bfseries\color{green!40!black},
  commentstyle=\itshape\color{purple},
  stringstyle=\color{orange},
  numbers=left,
  numberstyle=\scriptsize\color{black},
  numbersep=8pt,
  morekeywords={function}, %
  keywordstyle=[2]\bfseries, %
  escapeinside={*@}{@*}, %
  xleftmargin=2em, xrightmargin=0em,
}

\begin{document}

\title{PolyPUM: High Performance Processing-Using-DRAM\\ via Dynamic Number Representation Selection}
\author{
{Konstantinos Sgouras$^{1}$}\quad
{{\.I}smail Emir Y{\"u}ksel$^{1}$}\quad
{Harsh Songara$^{1}$}\quad
{F. Nisa Bostanc{\i}$^{1}$}\\
{Konstantina Koliogeorgi$^{1}$}\quad
{Nika Mansouri Ghiasi$^{1}$}\quad
{Ataberk Olgun$^{1}$}\\
{Konstantinos Kanellopoulos$^{1}$}\quad
{Onur Mutlu$^{1,2}$}\\
{\normalsize $^{1}$ETH Z{\"u}rich}\quad
{\normalsize $^{2}$New York University}
}

\maketitle

    \renewcommand{\headrulewidth}{0pt}
    \fancypagestyle{firstpage}{
        \fancyhead{}
        \fancyhead[C]{
      }
    \renewcommand{\footrulewidth}{0pt}
    }
  \thispagestyle{firstpage}

\pagenumbering{arabic}

\begin{abstract}

Processing-using-DRAM (PUD) is a promising paradigm that leverages the analog operational properties of DRAM to perform massively parallel logic operations, offering high throughput and energy efficiency with low area cost.
Many PUD architectures use a single, static number representation, bit-serial binary, in which arithmetic operations incur high latency: (1) addition must process all bits sequentially because of carry propagation, and (2) multiplication consists of many addition operations, compounding this latency.
Our key observation is that no single number representation delivers the best performance across all PUD-offloadable loops, so adopting multiple alternative representations beyond bit-serial binary greatly reduces the latency of PUD arithmetic operations.
Selecting the best-performing representation for each loop, however, poses three challenges: (1) loops differ in their characteristics (e.g., operations and iteration counts), which are often known only at runtime, (2) alternative representations create a complex trade-off space across supported operations, parallelism, and latency, and (3) converting data between representations incurs additional latency.

To address these challenges, we propose PolyPUM, a hardware/ software PUD framework that selects a suitable number representation across all loops during compile time and runtime.
PolyPUM consists of three main components: on the software side (1) the PolyPUM Compiler, and on the hardware side (2) the Representation Selection Engine, and (3) the hardware conversion units.
The PolyPUM Compiler uses an integer linear programming (ILP) solver that (1) navigates the representations' trade-off space and (2) jointly optimizes the representation selection across all loops in an executable, accounting for conversions between loops.
Since this selection depends on runtime-resolved values (e.g., loop iterations), the Representation Selection Engine reads compiler-generated rules from the executable and selects the correct representation during execution.
Alternative representations introduce additional conversion overheads, thus we design lightweight hardware conversion units for each evaluated representation.
We study PolyPUM using eight number representations, two of which we are the first to map onto and evaluate for PUD systems.

We evaluate PolyPUM end to end on 45 workloads using a cycle-accurate simulator, against four state-of-the-art PUD designs, a high-end CPU, and a GPU.
PolyPUM improves performance by 1.62$\times$ over Proteus, the best-performing prior PUD design, and reduces energy by 1.34$\times$.
PolyPUM provides 1.15$\times$ the performance per area and 1.25$\times$ the performance per Watt of the CPU end to end, and 2.46$\times$ and 1.60$\times$ those of the GPU, respectively.

\end{abstract}

\section{Introduction}
\label{sec:introduction}

Modern computing systems are processor-centric~\cite{mutlu2019processing,mutlu2020modern}: they require frequent data movement between processing elements (e.g., CPU, GPU) and main memory (e.g., DRAM), leading to significant performance and energy overheads.
As data sets grow, data movement between the processor and main memory is an increasingly significant bottleneck across a wide variety of computing systems and applications~\cite{li2017drisa,besta2021sisa,li2018scope,seshadri2016buddy,seshadri2015fast,seshadri2016processing,seshadri2017ambit,seshadri2019dram,wu2022dram,xin2019roc,seshadri.bookchapter17,seshadri2013rowclone,xin2020elp2im,seshadri2018rowclone,ferreira2022pluto,deng2018dracc,angizi2019graphide,deng2019lacc,sutradhar2021look,sutradhar2020ppim}.
Processing-in-memory (PIM)~\pimCites alleviates this bottleneck by adding computation capability to memory. PIM architectures follow two main approaches~\cite{mutlu2020modern,ghose.ibmjrd19}: (1) processing-near-memory (PNM)~\pnmCites, which adds logic near the memory arrays, and (2) processing-using-memory (PUM)~\pumCites, which uses the analog operational properties of the memory arrays to perform computation.
Processing-using-DRAM (PUD)~\drampum is a PUM approach that performs computation directly inside DRAM. PUD uses the analog operational properties of the DRAM circuitry to enable massively parallel in-memory computation.
Prior work demonstrates a growing set of PUD primitives\PUMPrimitivesCites, including in-DRAM row copy\PUMRowCopyCites, Boolean logic\PUMBooleanCites, and arithmetic operations\PUMArithmeticCites.

\begin{figure}[t]
	\centering
	\includegraphics[width=\columnwidth]{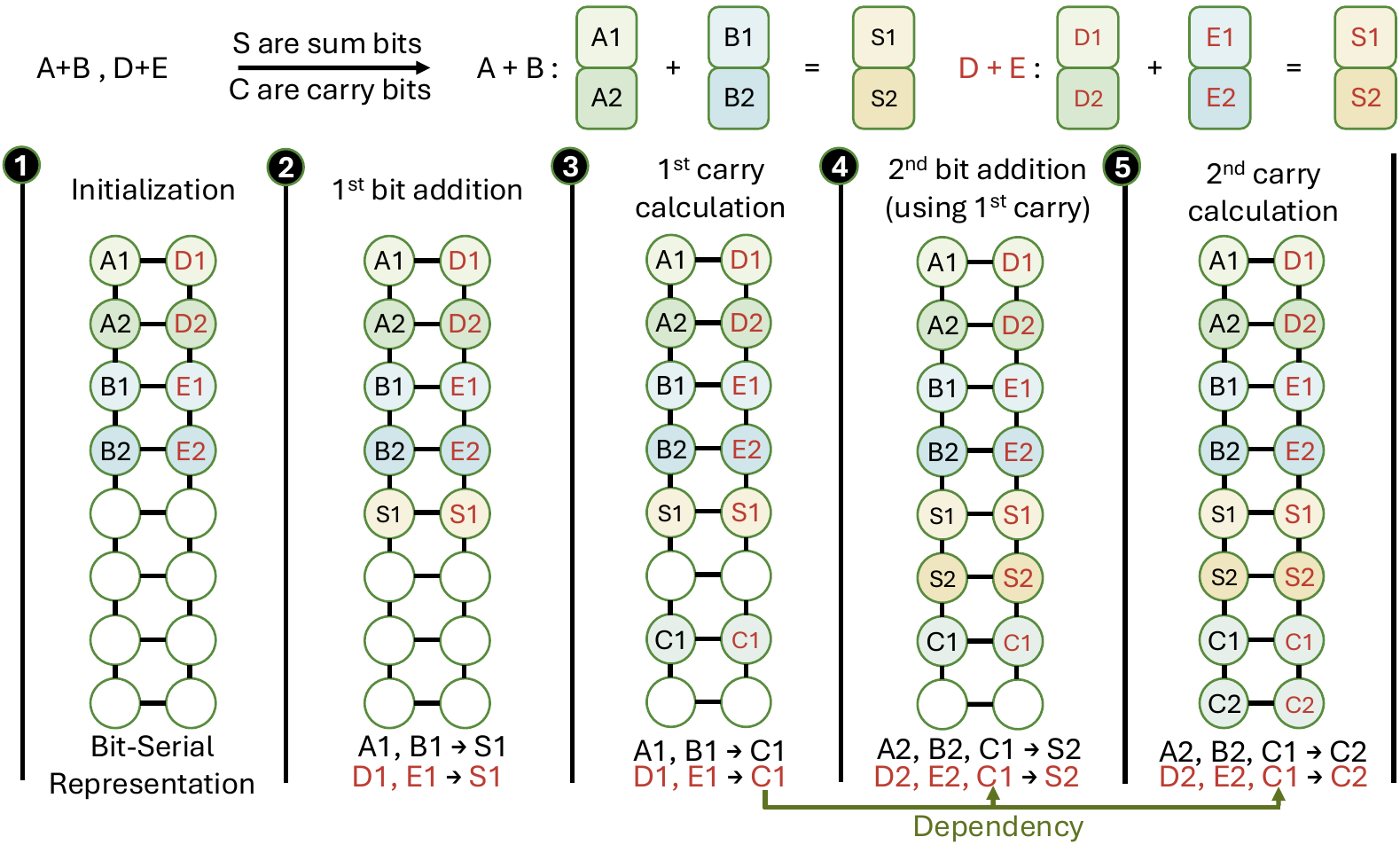}
	\caption{Example of a 2-bit addition in bit-serial PUD.}
	\label{fig:bit_serial_layout}
\end{figure}

PUD-based systems can leverage these primitives to accelerate data-intensive workloads by offloading code segments (i.e., loops whose independent iterations execute in parallel across columns) to DRAM.
These code segments must follow the SIMD execution model (i.e., be vectorizable), since there is no inter-column communication in DRAM.
In the workloads we analyze, 80.2\% of loops are vectorizable and they account for 79.7\% of total execution time.
PUD-based systems often employ a bulk, bit-serial execution model~\cite{seshadri2019dram}, where each column holds one value, with its $i$th bit stored in the $i$th row (Fig.~\ref{fig:bit_serial_layout}).
Each Boolean primitive operates across an entire row, and thus all columns, offering massive internal parallelism (e.g., 1024 columns in DDR4~\cite{standard2012jesd79}).
However, it incurs high latency for arithmetic operations.
In an addition operation, the carry propagates through all bit positions, leading to a long sequence of serialized in-memory operations (Fig.~\ref{fig:bit_serial_layout}).
Multiplication compounds this latency, since it consists of many addition and shift operations.
Alternative number representations, however, are not bound by the latency carry propagation and accelerate specific arithmetic operations.
For example, the carry-save representation (\S\ref{sec:background:number_systems}) splits a value into multi-bit digits and stores each digit with extra overflow bits, so carries propagate within each digit instead of across the entire value.
Carry-save therefore performs a 32-bit addition with up to 16$\times$ fewer PUD commands (Table~\ref{tab:number_systems:strengths_limitations}), but can be used only for loops containing exclusively additions and subtractions (21.5\% of the loops in our workloads).
Other representations accelerate different operations, and therefore different loops.
Across our workloads, each of the eight representations we study is the fastest choice for at least one loop, and the fastest representation outperforms the second-fastest by up to 8.3$\times$ on average (\S\ref{sec:motivation:diversity}). We therefore observe that \emph{no single representation delivers the best performance across all PUD-offloadable code segments}, so supporting a variety of representations significantly improves PUD performance.

Selecting the best representation across loops, however, is non-trivial, for three reasons.
First, loops are heterogeneous in both iteration count and operation mix.
As a result, a suitable representation for a short, addition-only loop is a poor fit for a long, multiplication-heavy one.
Second, the representations themselves span a complex trade-off space along four axes (\S\ref{sec:motivation:flip}): (1) the operations they support, (2) the parallelism they expose (i.e., how many values fit in one DRAM row), (3) their per-operation latency, and (4) the cost of converting data into and out of each representation's DRAM layout.
Third, the number representation choice of a loop also impacts its neighboring loops.
If two neighboring loops use the same representation, their shared operands stay in the PUD layout, avoiding a round-trip conversion.
Therefore, the assignment of number representations to loops is a global optimization problem that requires weighing all four axes of every candidate against each loop's characteristics and the data dependencies between them.

To address this challenge, we propose PolyPUM, a hardware/software framework that selects the best number representation for each PUD-offloadable code segment across compile time and runtime.
PolyPUM consists of three components: (1)~the PolyPUM Compiler, (2)~the Representation Selection Engine, and (3)~the HW Conversion Units.
First, assigning representations to loops is a complex global optimization problem.
The PolyPUM Compiler formulates it as an integer linear program (ILP) that (1)~uses a cost model to estimate the PUD execution cost of every candidate representation for every loop, (2)~jointly selects the representation of all loop accounting for the conversion overheads between them, and (3)~keeps a loop on the CPU when no candidate beats a CPU cost model estimate.
Second, for some loops, the selection depends on values known only at runtime, such as the iteration count.
The Representation Selection Engine handles these dynamic values by embedding all candidate representations in the executable and resolving the correct one during execution.
Third, alternative representations introduce high overheads when converting between standard binary and their PUD layouts.
Thus, we design and add the HW Conversion Units to the memory controller, one for each evaluated representation, and explore which combination delivers the best performance per unit area.

PolyPUM can leverage any number of representations, provided each has been mapped onto PUD.
Mapping a representation means deriving its PUD layout and analyzing it across four axes: (1)~supported operations, (2)~parallelism, (3)~per-operation latency, and (4)~conversion overhead, which are the inputs to PolyPUM's cost model.
In this study, we map eight representations (\S\ref{sec:number_systems}), two of which (PVR-K2, LNS-EX) have never been mapped onto or evaluated for PUD, to the best of our knowledge.

We evaluate PolyPUM in a cycle-accurate simulator (Ramulator~2.0) on 45 workloads~\cite{mimdramgithub,pouchet2012polybench}, against four state-of-the-art PUD designs, a high-end CPU, and a GPU.
PolyPUM improves end-to-end performance by 1.94$\times$ over SIMDRAM and by 1.62$\times$ (up to 6.5$\times$) over the state-of-the-art Proteus~\cite{proteusextended}, and reduces energy by 1.52$\times$ and 1.34$\times$, respectively.
PolyPUM provides 1.15$\times$ the performance per area and 1.25$\times$ the performance per Watt of the CPU end to end, and 2.46$\times$ and 1.60$\times$ those of the GPU, respectively.
We also analyze the benefit that comes from the cost model and from the new representations separately.
The HW conversion units for all representations account for only 0.04\% of the CPU's die area and reduce the conversion overhead from 31\% to 4.3\% (5.1\% for the three most used units alone).
\emph{We plan to open-source the PolyPUM implementation.}

\head{Contributions}
We make the following major contributions:
\begin{itemize}
	\setlength{\itemsep}{0pt}
	\setlength{\topsep}{2pt}
	\setlength{\parsep}{0pt}
	\setlength{\partopsep}{0pt}
	\setlength{\leftmargin}{1em}
	\item We propose PolyPUM, a hardware/software framework that selects the best number representation for each code segment at compile time and runtime.
	\item We propose the PolyPUM Compiler, which formulates number representation assignment as an integer linear program (ILP) that jointly selects the representation of every loop, accounting for the conversions between loops, and decides which loops to offload to PUD.
	\item We introduce the Representation Selection Engine, which handles dynamic representation choices (e.g., choices that depend on a loop's iterations) by embedding the candidate representations in the executable and committing to the appropriate one during execution.
	\item We design and add the HW Conversion Units to the memory controller, and explore which ones deliver the best performance per unit area.
	\item We map eight number representations onto PUD by analyzing them across four axes: supported operations, parallelism, per-operation latency, and conversion overhead. Two of these eight representations have never before been mapped onto or evaluated for PUD.
\end{itemize}

\section{Background}
\label{sec:background}

This section reviews DRAM organization, and then summarizes widely-used PUD primitives that we build upon. For more details on DRAM and PUD, we refer the readers to prior works ~\drampumbackground.

\subsection{DRAM Organization}
\label{sec:background:organization}

\begin{figure}[H]
	\centering
	\IfFileExists{\detokenize{figures/dram_organization-crop.pdf}}{%
		\includegraphics[width=\linewidth]{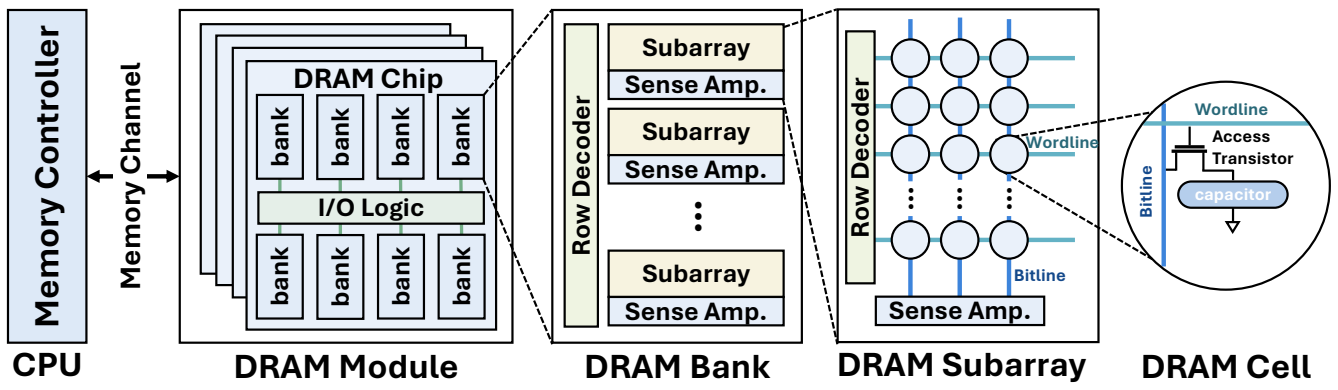}%
	}{%
		\fbox{\parbox{0.97\linewidth}{\vspace{0.8em}\centering
		Placeholder for DRAM organization figure.\\
		(Expected file: \texttt{figures/placeholder.png})\vspace{0.8em}}}%
	}
	\caption{DRAM organization.}
	\label{fig:dram_organization}
\end{figure}

Fig.~\ref{fig:dram_organization} shows the hierarchy of a typical DRAM system~\drambackgroundCites.
A DRAM \emph{module} contains several DRAM \emph{chips}, each chip contains multiple \emph{banks}, and each bank consists of many two-dimensional arrays of DRAM cells, commonly referred to as \emph{subarrays}.
Each subarray contains (1) rows and columns of DRAM cells (with kilobytes of data per row in modern organizations~\cite{kim2018solar}), (2) a local row decoder that drives a local wordline, and (3) a local row buffer implemented as a row of sense amplifiers (SAs) that latches the data of the activated row.

\head{DRAM operation}
To serve a request, the memory controller typically issues three commands.
First, \texttt{ACTIVATE} (\texttt{ACT}) connects each cell in the selected row to its local bitline.
The cell shares its charge with the bitline, slightly raising or lowering the bitline voltage depending on whether the cell holds a logical `1' or `0'.
The local row buffer senses and amplifies these small deviations, while simultaneously restoring the cell charge.
Second, \texttt{READ} (\texttt{RD}) returns a cache line from the local row buffer (and \texttt{WRITE} updates it).
Third, \texttt{PRECHARGE} (\texttt{PRE}) closes the row by disconnecting cells from the bitlines and returning the bitlines to a reference voltage.
The corresponding latency is $t_{RP}$.

\subsection{Processing-Using-DRAM}
\label{sec:background:PUD}

\head{Majority-based bitwise logic inside DRAM}
Ambit~\cite{seshadri2017ambit} shows that simultaneously activating three rows on the same bitline causes the sense amplifier to compute the Boolean \emph{majority} of the three cell values on that bitline.
By dedicating two constant rows (all-0 and all-1), one can derive conventional logic from majority: $\mathrm{MAJ}(A,B,0)=A\wedge B$ and $\mathrm{MAJ}(A,B,1)=A\vee B$.
Ambit also implements \texttt{NOT} and thus offers a functionally-complete set of primitives.

\head{From logic primitives to full operations}
SIMDRAM~\cite{hajinazarsimdram} performs more complex operations (e.g., relational operators, arithmetic, and other operations).
Conceptually, SIMDRAM provides an end-to-end flow with three steps.
First, the target operation is converted from an AND/OR/NOT representation into a \emph{majority-inverter graph} (MIG) representation using MAJ/NOT and then optimized to reduce the number of required operations.
Second, it allocates physical DRAM rows for the operation's inputs, outputs, and temporaries, and translates the optimized MAJ/NOT graph into a \emph{microprogram} (\,$\mu$Program\,) consisting of DRAM command sequences.
Third, at runtime, a control unit (located inside the memory controller), first flushes the caches to maintain coherence and then issues the $\mu$Program's command sequences to DRAM when the CPU encounters a SIMDRAM instruction, and the final result remains in DRAM for later use or retrieval.

\head{Branches and control flow (predication)}
General control flow is challenging in DRAM-based PIM because DRAM command sequences are most efficient when they are regular and applied uniformly across many elements.
SIMDRAM addresses this by supporting \emph{predication}, treating an \texttt{if-then-else} as a data-parallel multiplexer. First, it computes both candidate results ("then" and "else") and then uses a predicate (mask) array to select, element-wise, which candidate becomes the output.
This predication model avoids per-element branch divergence inside DRAM and turns branches into regular, bandwidth-friendly bulk operations.
However truly irregular control flow (e.g., nested loops with data-dependent loop iterations) still typically requires CPU/compiler support.

\subsection{Alternative Number Representations}
\label{sec:background:number_systems}

Modern processors typically represent integers in standard binary, using two's complement for signed values. Prior PUD works operate on integer arithmetic, and therefore represent real-valued data in fixed-point format~\cite{hajinazarsimdram,ferreira2022pluto,sutradhar2020ppim,sutradhar2021look,proteusextended}.
Fixed-point values use the same encoding as integers, with an implied binary point.
However, there are also alternative ways to represent an integer.

\head{Bit-Serial Binary (BSB) and Bit-Parallel Binary (BPB)}
In BSB and BPB, a value is stored in standard binary.
 This encoding can be processed one bit at a time (BSB) or with all $N$ bits at once (BPB, as conventional CPUs do).

\head{Residue Number System (RNS)}
In RNS, integers are represented by a tuple of values called {\emph{residues}}.
{Each residue~$x_i$ is the result of modulo operation between the integer and the moduli~$m_i$.}
The moduli are pairwise coprime, allowing RNS to represent any integer in $0\le X<M$, where $M=\prod_i m_i$ is the product of the moduli.
{Addition and multiplication operations under RNS do \emph{not} require carry propagation across residues, allowing independent operations. RNS additions and multiplications are formed using:}
$(X\pm Y)\bmod m_i \equiv (x_i\pm y_i)\bmod m_i$ and $(X\cdot Y)\bmod m_i \equiv (x_i\cdot y_i)\bmod m_i$.

\head{Point-Value Representation (PVR)}
PVR stores a value implicitly by evaluating a low-degree polynomial whose coefficients are fixed-size chunks of the original integer.
Concretely, an $N$-bit integer is split into $k$ chunks, interpreted as coefficients $(a_0,\ldots,a_{k-1})$ of a polynomial $f(x)=\sum_{i=0}^{k-1} a_i x^i$, whose evaluations for a small set of points are stored.

\head{Carry-Save Representation (CS)}
Carry-save is a representation that eliminates inter-digit carry propagation.
An $N$-bit integer is split into $L=N/w$ digit positions of nominal width $w$ bits each, so digit $i$ carries weight $2^{iw}$: $X = \sum_{i=0}^{L-1} d_i\,2^{iw},\; d_i \ge 0$.
Addition can be performed independently for each digit.
In the carry-save layout the digits are \emph{wider} than $w$ bits, absorbing any overflow locally.

\head{Logarithmic Number System (LNS)}
LNS represents a value as a sign and a fixed-point encoding of its logarithm: $\ell = \log_2\lvert X\rvert$, with $s=0$ if $X>0$ and $s=1$ if $X<0$.

\section{Motivation}
\label{sec:motivation}

Current PUD schemes present three unique opportunities, and leveraging these opportunities presents three unique challenges.
We discuss them below.

\label{sec:motivation:pud_benefits}

\begin{figure}[H]
    \centering
    \includegraphics[width=\linewidth]{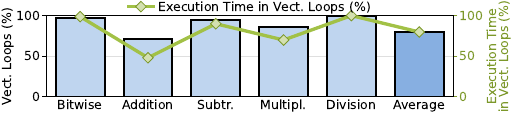}%
    \caption{Fraction of loops that are vectorizable (bars) and the fraction of total execution time spent inside vectorizable loops (line).}
    \label{fig:vectorizable_loops_info_headroom}
\end{figure}

\head{Opportunity 1: The majority of our workloads' execution is PUD-offloadable}
Because PUD executes the same operation across all columns of a DRAM row at once, it delivers the most benefit when a code segment (i.e., a loop) includes \emph{many independent operations} to fill the row.
Fig.~\ref{fig:vectorizable_loops_info_headroom} shows the vectorizability of our workloads (described in \S\ref{sec:methodology:workloads}) under a conservative vectorization model, grouped by the dominant operation inside their candidate loops.
We make two main observations.
\emph{(1)~Most loops are vectorizable.}
The bars in Fig.~\ref{fig:vectorizable_loops_info_headroom} report, for each workload group, the fraction of {vectorizable loops.}
On average, \textbf{80.2\%} of loops are vectorizable, and this fraction stays high across all groups.
\emph{(2)~Vectorizable loops dominate execution time.}
A high fraction of vectorizable loops is not enough.
These loops must also dominate execution time for vectorization to affect end-to-end performance.
The line in Fig.~\ref{fig:vectorizable_loops_info_headroom} reports the fraction of each workload's execution time spent inside vectorizable loops.
On average, vectorizable loops account for \textbf{79.7\%}{} of total execution time.

\begin{figure}[H]
    \centering
    \includegraphics[width=\linewidth]{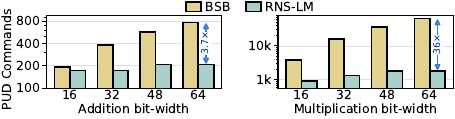}%
    \caption{PUD commands per operation under BSB and RNS-LM for addition and multiplication across operand bit-widths.}
    \label{fig:pumopsperloop}
\end{figure}

\head{Opportunity 2: The right number representation can dramatically reduce PUD arithmetic operation latency}
\label{sec:motivation:bitserialadd}
In a bit-serial PUD layout, the bits of a value are spread across rows (bit $i$ resides in row $i$), so the hardware processes \emph{one bit position at a time} across all columns.
Given $N$-bit operands $A$ and $B$, binary addition computes, for each bit position $i$:
$s_i = A_i \oplus B_i \oplus c_i$ and $c_{i+1} = \mathsf{MAJ}(A_i, B_i, c_i)$,
where $c_i$ is the carry-in to bit $i$ and $\mathsf{MAJ}$ is the majority function.
$c_{i+1}$ depends on $c_i$, so bit position $i+1$ cannot be computed until bit position $i$ completes.
As a result, the latency of addition scales linearly with $N$, even though each step operates across all columns in parallel.
Multiplication incurs even higher latency, since it forms shifted partial products, one per bit of the multiplier, and then combines them with a sequence of high-latency additions.
So a single multiplication compounds the cost of many addition operations.
Fig.~\ref{fig:pumopsperloop} shows the number of PUD commands required to perform one addition/multiplication for different operand bit-widths.
This command count grows with the bit-width and is considerably higher for multiplication than for addition.
\emph{Consequently, arithmetic-heavy loops incur very high latency in a bit-serial layout.}
Employing an alternative number representation, such as the residue number system (RNS-LM, described in \S\ref{sec:number_systems:pum_mapping}), can reduce the number of commands of an addition by 2.2$\times$ and of a multiplication by 12$\times$ for 32-bit operands, and by up to 3.7$\times$ and 36$\times$ for 64-bit operands. %
Thus we observe that \emph{alternative number representations can reduce the latency of PUD arithmetic.}

\head{Opportunity 3: Leveraging a variety of number representations can increase the performance of PUD}
\label{sec:motivation:diversity}
While a single alternative number representation can reduce the latency of PUD arithmetic operations, we ask whether a variety of number representations can improve the performance of PUD-offloadable loops, and by how much, across many diverse workloads and workload sizes.
To answer this question, we study the performance of PUD-offloadable loops under the eight number representations described in \sect{\ref{sec:number_systems:pum_mapping}}.
For every offloadable loop, we find the representation that minimizes its PUD latency, and we record both the winning representation and its speedup over the second-best representation for that loop (using the methodology in \sect{\ref{sec:methodology:pumconfigs}}).
We make two observations.

\begin{figure}[H]
    \centering
    \includegraphics[width=\linewidth]{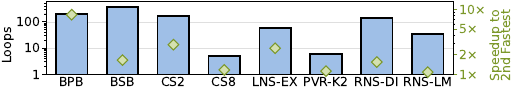}%
    \caption{Number of loops for which each representation is the fastest (bars) and, for the loops each representation wins, the geometric-mean speedup over the second-fastest representation (diamonds).}
    \label{fig:motivation:headroom}
\end{figure}

\emph{First, different loops favor different representations.}
Fig.~\ref{fig:motivation:headroom} (bars) reports, for each representation, the number of loops for which it is the fastest choice.
All eight representations are fastest for at least one loop, each suited to loops with different parameters, and the wins spread across the full set of representations.
Thus every representation we add can potentially accelerate loops that the existing ones handle poorly.

\emph{Second, the gap between the fastest and the next-fastest representation is often large.}
Fig.~\ref{fig:motivation:headroom} (diamonds) reports the average speedup of the fastest representation over the second-fastest.
The largest margin belongs to BPB (8.3$\times$), which wins bitwise loops that every other representation must process one bit at a time, and LNS-EX (2.5$\times$), which turns multiplications into additions.
Even the smaller margins can significantly improve performance, because a 10-20\% per-loop gain compounds across many offloadable loops.
We conclude that a variety of representations can offer significant performance improvements across different loops.

Together, these opportunities show that no single representation is fastest for every PUD-offloadable loop.
\emph{Selecting} the right representation per loop can substantially increase PUD performance.
Making that selection correctly, however, presents three challenges.

\begin{figure}[H]
    \centering
    \includegraphics[width=\linewidth]{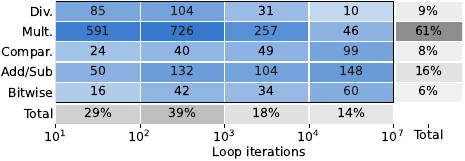}
    \caption{Number of loops by iterations and by dominant operation type.}
    \label{fig:loopitercdf}\label{fig:loopopmix}
\end{figure}

\head{Challenge 1: Loops are heterogeneous, so a single representation is inefficient}
\label{sec:motivation:loops}
Two properties determine which number representation is more suitable for a candidate loop: (1) the number of iterations (sometimes known only at runtime) and (2) the operations they perform.
Fig.~\ref{fig:loopitercdf} shows that loops vary widely in both.
Iteration counts span six orders of magnitude: 68\% of loops run fewer than $10^3$ iterations per invocation, while 14\% exceed $10^4$.
In PUD, a loop's iteration count sets how many values must be processed in parallel.
Since representations expose different degrees of parallelism (i.e., how many values fit in one DRAM row), iteration count affects which representation each loop should use.
Operation types also vary significantly: (1) different arithmetic operations appear in our workloads with multiplication appearing in 61\% of the loops, followed by additions/subtractions at 16\% and divisions at 9\%, and (2) every operation type appears at every iteration range.
The operation types constrain which representations a loop can use: a representation limited to addition (e.g., CS8), for example, cannot serve a multiplication-heavy loop.
Together, iteration count and operation mix make loops highly heterogeneous, so no fixed representation performs well for every loop.

\head{Challenge 2: Alternative number representations create a complex trade-off space that makes selecting among them non-trivial}
\label{sec:motivation:flip}
Representations differ along four axes.
\emph{(1)~Supported operations} decide which loops are legal candidates, because a representation without multiplication (e.g., CS8) cannot be used a loop that performs multiplications.
\emph{(2)~Parallelism} is the number of columns each value occupies, and it sets how many values fit in a DRAM row, and thus how many the substrate processes at once.
\emph{(3)~Per-operation latency} can differ by orders of magnitude even among representations that support the same operation, so the best choice also depends on which operations a loop performs and the latency of each one.
\emph{(4)~Conversion latency} is caused because values must be converted from their native binary form into that representation's layout, and the results must be converted back afterward. Because this cost is paid once per loop, it is amortized only when a loop performs many operations.

\begin{figure}[H]
    \centering
    \includegraphics[width=\linewidth]{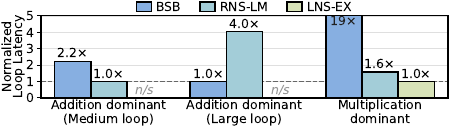}%
    \caption{Total PUD latency of three example loops under BSB, RNS-LM, and LNS-EX, normalized per loop to the fastest representation.}
    \label{fig:motivation:flip}
\end{figure}

To see how these axes interact, we evaluate three example loops using bit-serial binary (BSB), the residue number system (RNS-LM), and the logarithmic number system (LNS-EX). Fig.~\ref{fig:motivation:flip} reports the total PUD latency of each loop with each representation, normalized to the fastest representation for that loop. We draw three key observations.
\emph{First, an addition-dominant loop favors RNS-LM.}
RNS-LM has a far lower per-addition latency than BSB, but uses more columns per value.
This loop, however, is small enough to fit within the available parallelism even under RNS-LM.
\emph{Second, a similar addition-dominant loop with more iterations favors BSB.}
Once the iteration count exceeds the available parallelism, the loop requires multiple PUD
invocations. Since BSB requires fewer columns than RNS-LM, it can execute the larger loop with
fewer invocations. Thus BSB is faster overall despite its higher per-addition latency.
\emph{Third, a multiplication-dominant loop favors LNS-EX.}
LNS-EX turns every multiplication into a single addition.
However, LNS-EX supports only multiplication, so it cannot execute the addition-dominant loops.

{}

\begin{figure}[H]
    \centering
    \includegraphics[width=\linewidth]{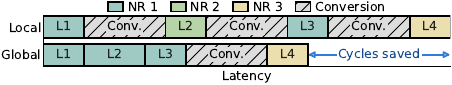}
    \caption{Example of local vs. global number representation (NR) selection for four loops.}
    \label{fig:motivation:global}
\end{figure}

\head{Challenge 3: Representation selection is a global optimization problem}
\label{sec:motivation:global}
Consecutive loops often operate on the same data: the values one loop produces are the inputs of the next.
When two such loops use the same number representation (NR), the shared values stay in the PUD layout and there is no need to convert the shared data.
Consequently, by choosing a number representation for each loop locally we are potentially sacrificing performance
Fig.~\ref{fig:motivation:global} illustrates this with four loops , each reading the previous loop's output.
\emph{Local} selection gives every loop its fastest number representation, so all data shared between loops requires conversion.
\emph{Global} selection keeps L1-L3 in NR~1. This makes L2 slower, but there is no conversion between the first three loops thus saving cycles in the end-to-end execution.
\emph{Representation selection must therefore be a global optimization problem consider all loops of a program jointly.}

These challenges show that no single factor decides the best representation: it depends on each loop's size and operation mix, on each representation's properties, and on the inter-loop data layout conversions.
\emph{Selecting number representations is therefore non-trivial and requires a systematic framework that jointly optimizes the representation choice across all loops of a program.}

\section{Mapping Number Representations to PUD}
\label{sec:number_systems}

\begin{figure}[H]
    \centering
    \includegraphics[width=\columnwidth]{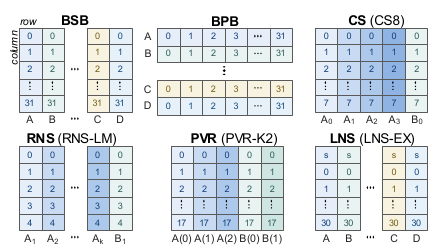}%
    \caption{Data layout of each number representation in a DRAM subarray.}
    \label{fig:number_systems:layouts}
\end{figure}

 First, we analyze the number representations used throughout this work.
 Table~\ref{tab:number_systems:ops} summarizes, for each representation, (1)~the operations it supports in PUD and (2)~its layout cost in columns per value ($C$) and rows per column ($R$).
 \fig{\ref{fig:number_systems:layouts}} shows the corresponding data layouts.
Table~\ref{tab:number_systems:strengths_limitations} provides a qualitative summary of the key strengths and limitations of each representation for PUD execution.
BSB and BPB are the standard layouts of prior PUD work~\cite{hajinazarsimdram,proteusextended}.
In the remainder of this section, we describe how we map the four number representation families onto PUD: residue (RNS-LM, RNS-DI), point-value (PVR-K2), carry-save (CS2, CS8), and logarithmic (LNS-EX) representations.

\label{sec:number_systems:pum_mapping}

\begin{table}[H]
\centering
\scriptsize

\caption{Operations each number representation supports in PUD (\cmark, \xmark), columns per value ($C$, more columns reduce parallelism), and rows per column ($R$, more rows increase latency) for 32-bit values.}
\label{tab:number_systems:ops}
\resizebox{\columnwidth}{!}{%
\begin{tabular}{l c c c c c c r r}
\toprule
\textbf{Abbrev.} & \textbf{Add} & \textbf{Mul} & \textbf{Bitwise} & \textbf{Eq} & \textbf{Cmp} & \textbf{Sel} & \textbf{C} & \textbf{R} \\
\midrule
BSB & \cmark & \cmark & \cmark & \cmark & \cmark & \cmark & 1 & 32 \\
BPB & \xmark & \xmark & \cmark & \xmark & \xmark & \xmark & 32 & 1 \\
CS2 & \cmark & \xmark & \xmark & \cmark & \cmark & \cmark & 16 & 2 \\
CS8 & \cmark & \xmark & \xmark & \cmark & \cmark & \cmark & 4 & 8 \\
PVR-K2 & \cmark & \cmark & \xmark & \cmark & \xmark & \xmark & 3 & 18--53 \\ %
RNS-DI & \cmark & \cmark & \xmark & \cmark & \xmark & \xmark & 8--17 & 5--7 \\
RNS-LM & \cmark & \cmark & \xmark & \cmark & \xmark & \xmark & 8--18 & 5--7 \\
LNS-EX & \xmark & \cmark & \xmark & \xmark & \xmark & \cmark & 1 & 40--72 \\ %
\bottomrule
\end{tabular}%
}
\end{table}

\begin{table*}[t]
\centering
\scriptsize

\caption{Qualitative comparison of number representations for PUD: key strengths and limitations of each representation.}
\label{tab:number_systems:strengths_limitations}
\resizebox{\textwidth}{!}{%
\begin{tabular}{l l l}
\toprule
\textbf{Abbrev.} & \textbf{Strengths} & \textbf{Limitations} \\
\midrule
BSB & Supports all operations with maximal parallelism ($C=1$). & Arithmetic latency grows with bit-width. \\
BPB & Supports only bitwise operations with no conversion. & No arithmetic or comparison and uses n columns for an n-bit integer. \\
CS2 & Lowest addition latency (16$\times$ fewer commands per addition than BSB). & Lowest parallelism ($C=16$), no multiplication, and at most 9 additions per digit. \\
CS8 & Carry-free addition with only $C=4$ columns. & 4$\times$ slower addition than CS2, no multiplication, and at most 15 additions per digit. \\
RNS-LM & Carry-free addition and multiplication (12$\times$ fewer commands per multiplication than BSB). & Uses many columns ($C$ from 8 to 18) and supports no comparison operations. \\
RNS-DI & Same as RNS-LM but also supports division by constants. & Up to one more column than RNS-LM and no comparison operations. \\
PVR-K2 & Carry-free addition and multiplication with only $C=3$ columns. & At most one multiplication per dependence chain and no ordered comparison. \\
LNS-EX & Multiplication as a log addition (19$\times$ fewer commands than BSB) with $C=1$. & Supports only multiplication of at most two values and sign operations. \\ %
\bottomrule
\end{tabular}%
}
\end{table*}

\head{Residue Number System (RNS-LM and RNS-DI)}
As discussed in \sect{\ref{sec:background:number_systems}}, RNS performs addition, subtraction, and multiplication independently on each residue.
In the PUD layout, we therefore store each residue in its own column (\fig{\ref{fig:number_systems:layouts}}), so $C=k$, where $k$ is the number of moduli, and $R$ is the bit-width of the largest modulus.
The compiler sizes the moduli based on the operations of each loop, so a loop that performs multiplications needs more moduli than one that performs addition (Table~\ref{tab:number_systems:ops}).
Furthermore, the compiler bounds every value of the loop and chooses moduli whose product exceeds the range of every stored value, so no residue overflows
When a loop uses values of other PUD kernels or previous loop invocations (e.g., \texttt{C += A*B} in gemm), the range covers all invocations that keep the value in PUD, which adds up to five moduli in our analysis.
The per-operation latency scales with the residue width, not with the operand width.
We evaluate two variants:
(1) \emph{RNS-LM} uses the largest primes of the narrowest residue width that can cover the range (e.g., the primes $31, 29, \ldots, 7$, i.e., 5-bit residues, for the sum of two 32-bit values, and primes up to 61, i.e., 6-bit residues, for a 64-bit product), minimizing the number of columns.
(2) \emph{RNS-DI} adds one extra residue $x \bmod Q$ ($Q \in \{2,4,8,3,5\}$), in every column, which makes division by a constant possible.

\head{Point-Value Representation (PVR-K2)}
PVR-K2 uses 2 chunks of 16 bits, so $f(x)=a_0+a_1x$, and stores $f$ at the points $x\in\{0,1,2\}$, one per column (\fig{\ref{fig:number_systems:layouts}}), giving $C=3$ and $R=18$.
Addition and multiplication are performed independently in each column, because the product of two degree-1 polynomials has degree 2 and can therefore still be stored using 3 columns.
A second multiplication on the same value would raise the degree beyond what three points can represent, so PVR-K2 supports at most one multiplication in each loop body.
As in RNS, the compiler sizes the rows of every value from its range, so no point value overflows: an input needs 18 rows, a product 36, and a value kept in PUD across invocations up to 53.

\head{Carry-Save (CS2 and CS8)}
As discussed in \sect{\ref{sec:background:number_systems}}, carry-save performs addition independently for each digit.
In the PUD layout, we therefore store each $w$-bit digit in its own column (\fig{\ref{fig:number_systems:layouts}}), so a 32-bit value needs $C=32/w$ columns.
Each digit starts with $w$ rows and grows by at most one row per addition instead of propagating a carry to the next column.
We allow at most 5 rows per digit for CS2 and 12 for CS8, i.e., the sum of up to 10 and 16 digits (9 and 15 additions).
If a loop's required digits exceed this limit, we cannot use the representation.
The per-addition latency therefore scales with the digit width, not with the operand width.
CS2 has the lowest per-addition latency but the fewest values per row, whereas CS8 trades a higher per-addition latency for $4\times$ more parallelism.

\head{Logarithmic Number System (LNS-EX)}
In LNS (\sect{\ref{sec:background:number_systems}}), a value is stored as a sign bit and a fixed-point encoding of its base-2 logarithm.
Each value fits in a single column (\fig{\ref{fig:number_systems:layouts}}), so LNS-EX provides maximal parallelism: one sign row, one zero-flag row, and a fixed-point logarithm with 5 integer (the product gains one integer row from the addition's carry) and $F$ fraction bits.
Multiplication in LNS-EX is a fixed-point addition of logarithms, which is far cheaper than the multiplication of BSB.
The logarithm of an integer is irrational, so the conversion unit rounds it to $F$ fraction bits, i.e., each operand's logarithm is off by at most $2^{-(F+1)}$.
LNS-EX achieves bit-exact results by sizing $F$ to the result: with $F=n+1$ for an $n$-bit result, the decoded product of two values is within $|P|\cdot\ln 2\cdot 2^{-F} < 0.35$ of the exact product $P$, so the conversion unit recovers $P$ by rounding to the nearest integer.
LNS-EX therefore uses $F=33$ (40 rows) for 32-bit results and $F=65$ (72 rows) for loops that store 64-bit products, and it keeps no per-value state outside DRAM.
We verify the conversion units exhaustively for every product of two values that fits in 32 bits and for $5\times10^9$ 64-bit products.
LNS-EX supports \emph{only} multiplication of at most two values (including by a constant) and sign-based operations (negation, absolute value, sign tests).

\section{PolyPUM Design}
\label{sec:PolyPUM:implementation}

We introduce PolyPUM, a hardware-software framework that automatically selects which loops to offload to PUD and the fastest number representation for each, across compile time and runtime.

\subsection{Overview}

\label{sec:PolyPUM:overview}

\begin{figure}[H]
    \centering
    \includegraphics[width=\columnwidth]{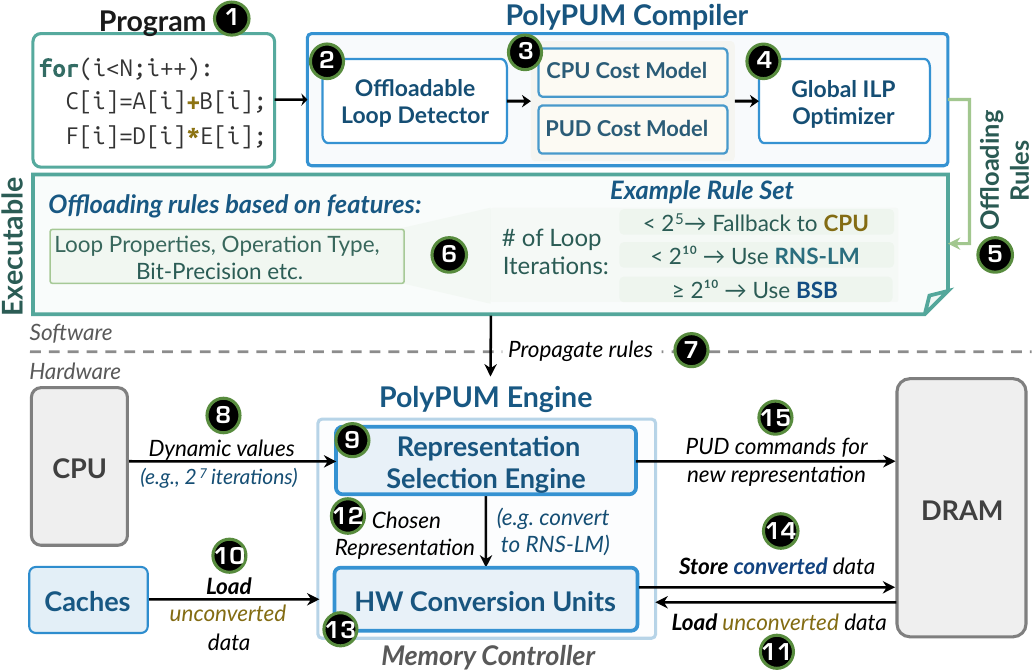}%
    \caption{Overview of PolyPUM.}
    \label{fig:overview}
\end{figure}

Fig.~\ref{fig:overview} provides an overview of PolyPUM.
At compile time, the input \textit{Program}~\circlednumber{1} contains a loop that performs both addition, \texttt{C[i] = A[i] + B[i]}, and multiplication, \texttt{F[i] = D[i] * E[i]}.
The \textit{PolyPUM Compiler} analyzes the program to determine whether each loop should be offloaded to PUD and, if so, which number representation to use.
First, the \textit{Offloadable Loop Detector}~\circlednumber{2} checks whether the loop is vectorizable under the SIMD-style execution model supported by PUD and extracts its properties, operation types, and the operands' bit precision.
Second, the \textit{CPU Cost Model} and \textit{PUD Cost Model}~\circlednumber{3} use these loop properties to estimate the cost (1) of executing the loop on the CPU and (2) of executing the loop using each legal number representation on the PUD substrate.
Third, the \textit{Global ILP Optimizer}~\circlednumber{4} uses these estimates to select a number representation (or CPU execution) for all loops of the program jointly, accounting for the cost of converting the shared data between neighboring loops.
The compiler encodes these selections as \textit{Offloading Rules}~\circlednumber{5} in the \textit{Executable}~\circlednumber{6}, which determine whether each loop should be offloaded and, if so, which representation to use.
For example, the rule set in Fig.~\ref{fig:overview} specifies that a loop with fewer than $2^5$ iterations falls back to the CPU, a loop with fewer than $2^{10}$ iterations uses RNS-LM, and a loop with at least $2^{10}$ iterations uses BSB.

At runtime, the rules are propagated~\circlednumber{7} to the \textit{PolyPUM Hardware Engine}, a new hardware module that resides in the memory controller.
The PolyPUM Hardware Engine comprises two components: the \textit{Representation Selection Engine}, which resolves the compiler-generated rules using runtime values and produces representation-specific sequences of PUD commands, and the \textit{HW Conversion Units}, which convert the loop operands to the selected representation's layout.
The CPU supplies dynamic values~\circlednumber{8}, such as the loop iteration count, to the \textit{Representation Selection Engine}~\circlednumber{9} through a launch descriptor (\S\ref{sec:PolyPUM:interface}).
In the example, the runtime iteration count is $2^7$.
Because $2^5 \leq 2^7 < 2^{10}$, the engine applies the rules and selects RNS-LM~\circlednumber{12}.
The \textit{HW Conversion Units} obtain unconverted data (i.e., stored in standard binary format) from the cache hierarchy~\circlednumber{10} or DRAM~\circlednumber{11}, convert it to the selected representation~\circlednumber{13}, and store the converted data in DRAM~\circlednumber{14}.
Data that is already in the selected representation (e.g., because the previous offloaded loop already converted it to RNS-LM) is used without conversion.
Finally, the \textit{Representation Selection Engine} issues PUD commands for the newly selected representation~\circlednumber{15}, which, in this example, executes the loop using RNS-LM.

\subsection{PolyPUM Compiler}
\label{sec:PolyPUM:compiler}

The PolyPUM compiler (Fig.~\ref{fig:overview}~\circlednumber{2}--\circlednumber{5}) consists of four steps.
It \inum{1} detects the loops that can be offloaded to PUD, \inum{2} calculates the PUD cost of every number representation for each loop, \inum{3} selects between the available PUD number representations or the CPU execution for all loops jointly, and \inum{4} encodes the selection as per-loop \emph{rules} in the executable.

\head{Offloadable Loop Detector}
\label{sec:PolyPUM:llvm_pass}
PolyPUM implements an LLVM~\cite{lattner2004llvm} analysis pass, inspired by prior work (e.g., MIMDRAM~\cite{mimdramextended}), that identifies the loops that are vectorizable under the SIMD-style execution model of PUD.
For each such loop, the pass extracts three properties.
First, the \emph{operation types} and the operands' \emph{bit-width}, which determine the legal number representations applicable for the loop.
Second, the loop's \emph{iterations} either exactly or as a formula of the program's inputs.
Prior work shows that during compile time, 74–96\% (84–99\%) of the loops' iterations can be exactly extracted (or bounded)~\cite{lokuciejewski2009loop,demichiel2008orange}.
Third, the amount of \emph{shared data} between neighboring loops, that are not accessed by the CPU between the two loop executions.
These shared data can remain in the number representation data layout across loops without requiring conversion.

\head{Cost Models}\label{sec:PolyPUM:heuristic}
For each loop, PolyPUM estimates three costs as formulas of its number of iterations n:

\emph{(1) PUD cost.}
Each number representation $r$ executes an operation as a representation-specific sequence of AAP and AP commands~\cite{hajinazarsimdram}, whose counts we derive in \sect{\ref{sec:number_systems}} and optimize per loop.
An number representation also occupies $C_r$ columns per value (Table~\ref{tab:number_systems:ops}), which sets the number of values $P_r$ that the PUD substrate processes in parallel across a row, its banks, and its subarrays.
The PUD cost of loop $\ell$ in NR $r$ is
$\text{PUD}_{\ell,r}(n) = \lceil n/P_r \rceil \sum_{\text{op}\in\ell} (\text{AAP}_{\text{op},r}\, t_{\text{AAP}} + \text{AP}_{\text{op},r}\, t_{\text{AP}})$,
where $t_{\text{AAP}}$ and $t_{\text{AP}}$ are the command latencies derived from the DRAM timing parameters.

\emph{(2) CPU cost.}
PolyPUM estimates the CPU time of loop $\ell$ over its $I$ invocations as
$\text{CPU}_{\ell}(n) = I\,(\max(\lceil n/v \rceil\, t_{\text{iter}},\, n b/\text{BW}(F)) + t_{\text{exit}})$,
where $t_{\text{iter}}$ is the throughput of one iteration of the loop's machine code from static analysis~\cite{abel2022uica}, $v$ the vectorization factor, $b$ the bytes accessed per iteration, $\text{BW}(F)$ the bandwidth of the memory-hierarchy level that holds the loop's footprint $F$, and $t_{\text{exit}}$ the loop-exit misprediction penalty.
The first term of the $\max$ models compute-bound loops and the second models memory-bound loops.

\emph{(3) Conversion cost.}
The HW Conversion Units (\S\ref{sec:PolyPUM:hwconversionunits}) convert a value into the layout of the number representations $r$ in $c^{\text{in}}_r$ and back to binary in $c^{\text{out}}_r$ (Table~\ref{tab:number_systems:conv_breakdown}).
PolyPUM charges conversion only where the number representation changes: data accessed by the CPU, and data shared by two loops that use different number representations.
Data shared by two loops in the same number representation stays in the converted layout and costs nothing.

\head{Global Selection}\label{sec:PolyPUM:global}
PolyPUM selects the execution option of all loops jointly with an integer linear program (ILP).
Each loop $\ell$ can run on the CPU or in any of its legal number representations. We call these choices \emph{labels}.
A binary variable $x_{\ell,a}$ indicates whether loop $\ell$ uses label $a$, and each loop uses exactly one label: $\sum_{a} x_{\ell,a} = 1$ for every loop $\ell$.
The execution cost sums the cost of each loop under its selected label, i.e., $\text{CPU}_\ell$ or $\text{PUD}_{\ell,a}$ and the conversion of the data it does not share with neighboring loops: $\text{Cost}_{\text{exec}} = \sum_{\ell}\sum_{a} U_\ell(a)\, x_{\ell,a}$.
The conversion cost sums, for every pair of loops $u$ and $v$ that share data, the cost $M_{uv}(a,b)$ of converting that data when the two loops are using different number representations.
To keep the problem linear, a binary variable $y_{uv,a,b}$ indicates that loop $u$ uses label $a$ and loop $v$ uses label $b$, enforced by $\sum_{b} y_{uv,a,b} = x_{u,a}$ and $\sum_{a} y_{uv,a,b} = x_{v,b}$.
Then, $\text{Cost}_{\text{conv}} = \sum_{(u,v)}\sum_{a,b} M_{uv}(a,b)\, y_{uv,a,b}$.
The ILP minimizes $\text{Obj} = \text{Cost}_{\text{exec}} + \text{Cost}_{\text{conv}}$ using an off-the-shelf solver (HiGHS~\cite{huangfu2018highs}).

\begin{figure}[H]
    \centering
    \includegraphics[width=\columnwidth]{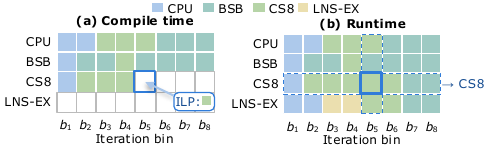}%
    \caption{During compile time ILP fills each cell of the rules table. During runtime the table is indexed using the previous number representation and the appropriate iteration bin.}
    \label{fig:compiler:tables}
\end{figure}

\head{Rules Tables}\label{sec:PolyPUM:tables}
The costs in the ILP depend on properties that are known only at runtime, such as each loop's iterations.
Solving the ILP for every combination of loop sizes requires $B^L$ solves for $L$ loops and $B$ possible sizes per loop (bins), i.e., 70~days for nine loops and $B{=}10$.
Instead, PolyPUM exploits two properties that are known when a loop is invoked: \inum{1} the loop's own runtime properties (e.g., its iterations $n$), and \inum{2} the number representation in which its input data currently resides.
The PolyPUM Compiler therefore stores one \emph{rules table} $T_\ell$ per loop, which is indexed at runtime by the iteration count $n$ and by the number representation of the loop's input (Fig.~\ref{fig:compiler:tables}).
To fill the table of each loop $\ell$, the compiler solves the ILP over $\ell$ and the loops that follow it for each pair of input number representation and iteration bin.
To determine the bins, PolyPUM (1) finds the iteration count $N$ beyond which the loop is dominated by the conversion latency (i.e., the best number representation does not change after this point), and (2) divides the range $[0, N]$ into $B$ log-spaced bins. Finally, rules tables can be applied to any property that could affect the number representation choice but is only known at runtime.

\begin{figure}[H]
    \centering
    \includegraphics[width=\columnwidth]{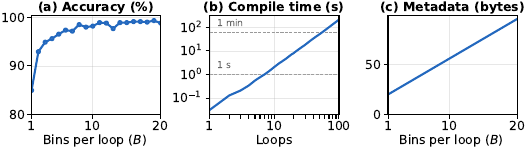}%
    \caption{Accuracy, and cost of the ILP solver}
    \label{fig:compiler:eval}
\end{figure}

\emph{Accuracy and Cost.}
First we explore the accuracy of the Rules Table ILP solver. With $B{=}10$ and $B{=}22$, 98.2\% and 99.7\% of loops receive the exact ILP's label (Fig.~\ref{fig:compiler:eval}a), and the resulting whole-program execution time is on average within 0.18\% and 0.03\% of the exact ILP's, respectively.
In our evaluation we use $B{=}10$.
Second we explore the compile latency and the metadata cost of the Rules Table.
Table construction requires $L \cdot B \cdot R$ ILP solves for $R$ NRs(Fig.~\ref{fig:compiler:eval}b), and the tables occupy $L \cdot B \cdot R \cdot \lceil \log_2(R{+}1) \rceil$ bits (Fig.~\ref{fig:compiler:eval}c).
With $B{=}10$ and $R{=}8$, each loop's table occupies 40~bytes, and construction takes 1.7~s for nine loops, which is the case for our largest program.

\subsection{Software-Hardware Interface}
\label{sec:PolyPUM:interface}

The software communicates with the PolyPUM Hardware Engine through a launch descriptor and a kernel launch instruction (\texttt{PUD\_LAUNCH}).
The descriptor is necessary because a kernel may access multiple operands and encoding this information directly in an instruction would not fit a fixed-width instruction.
We logically divide the descriptor into compiler-generated kernel metadata and per-invocation runtime metadata.
The interface operates in four steps: \inum{1} the compiler creates the invariant kernel metadata, \inum{2} the runtime supplies the invocation-specific metadata, \inum{3} the runtime and the OS handle allocation and address translation metadata, and \inum{4} the CPU launches the kernel by passing the descriptor's physical address to the PolyPUM engine.
We detail each step below.

\head{Compiler-Generated Kernel Metadata}
For every candidate loop, the compiler emits a descriptor template into a read-only data section of the executable.
The template identifies the kernel's operation sequence and per-opcode counts, the number and access mode (read-only, write-only, or read/write) of its operands, and the supported operand precisions.
It also contains the loop's rules table (\S\ref{sec:PolyPUM:tables}), the boundaries of its iteration bins, and the \emph{output convert range}, i.e., the part of the output that the CPU accesses before the next offloaded loop.
This information is invariant across invocations of the same loop and is therefore generated only once.
With $B{=}10$ and $R{=}8$, the rules table occupies 40~bytes, the bin boundaries 8~bytes, and each output convert range 8~bytes, i.e., 56~bytes for a loop with one output (Fig.~\ref{fig:compiler:eval}c).

\head{Runtime Metadata}
Before an invocation, the runtime allocates a hardware-visible launch descriptor in pinned memory and copies the compiler-generated template into it.
Each in-flight invocation uses a separate descriptor, which the runtime may reuse after that invocation completes.
The runtime updates the descriptor with values known only during execution: the actual iteration count, the dynamic operand width, and the number representation of the previous offloaded loop.
The runtime records the representation of each offloaded loop after its invocation, so that the next loop's launch descriptor can access it.

\head{Memory Allocation and Address Translation}
PUD operations require their operands to reside in the same subarray and to be row-aligned~\cite{hajinazarsimdram,mimdramextended}.
PolyPUM uses a PUD-aware allocator, as in prior PUD systems~\cite{hajinazarsimdram,mimdramextended}, which places the operands of each offloaded loop in the same subarrays.
Before an operand's first launch, the runtime registers it with the operating system.
Registration performs a bulk page table walk over all virtual pages covered by the operand range, checks the requested access permissions, makes the pages resident, and pins them.
The operating system returns their physical page numbers in virtual address order.
Each page-list entry also carries a bit (\texttt{is\_converted}) in its unused high-order bits, which marks that the page holds data in the previous offloaded loop's PUD layout.
The runtime reuses this list across launches while the operand remains registered and repeats the walk only if the operand is deregistered and later registered again.
It stores each launch descriptor and its page lists in pinned memory so that their physical addresses remain valid while the memory controller reads them.
When operands are not co-located, the HW Conversion Units (\S\ref{sec:PolyPUM:hwconversionunits}) gather them from the cache hierarchy and DRAM while converting them into the selected layout and write them into aligned rows.

\head{Launch and Completion}
The compiler replaces the loop entry with a PolyPUM launch sequence.
This sequence places the descriptor's physical address in a register and executes \texttt{PUD\_LAUNCH}.
\texttt{PUD\_LAUNCH} blocks the issuing thread until the kernel completes, similar to prior work~\cite{hajinazarsimdram,mimdramextended}.
The memory controller then fetches the descriptor and propagates it to the PolyPUM Hardware Engine described next.
As in prior PUD systems~\cite{hajinazarsimdram,mimdramextended}, before the kernel executes, the memory controller flushes the dirty cache lines of its input operands and invalidates the cache lines of its output operands, so that DRAM holds the latest data and the CPU does not read stale values.
Since the HW Conversion Units read input operands through the cache hierarchy, the flush overlaps with conversion.
Upon completion, the engine signals the core, which resumes execution (or executes the loop itself if the engine selected the CPU).
Only one thread uses the PUD substrate at a time and the memory controller can concurrently schedule ordinary CPU requests to other banks and subarrays.

\subsection{PolyPUM Hardware Engine}
\label{sec:PolyPUM:tripcount}
\label{sec:PolyPUM:hwengine}

As Fig.~\ref{fig:overview} shows, the PolyPUM Hardware Engine resides in the memory controller and contains two components: the \emph{Representation Selection Engine} and the \emph{HW Conversion Units}.

\head{Representation Selection Engine}
The Representation Selection Engine reads the compiler metadata (i.e., the loop's rules table, iteration bin boundaries, and output convert ranges), together with the runtime metadata, from the launch descriptor.
It indexes the rules table using (1) the runtime iteration count $n$ and (2) the number representation of the previous offloaded loop, and reads the corresponding entry $T_\ell$ (\S\ref{sec:PolyPUM:tables}).
Depending on the contents of the table, the engine either (1) executes the loop in the CPU by signaling the core to resume execution or (2) offloads the loop in PUD using the assigned representation.
If the loop is offloaded, the engine sends the selected representation to the HW Conversion Units and, after conversion completes, issues the selected representation's PUD command sequence to DRAM.

\head{HW Conversion Units}
\label{sec:PolyPUM:hwconversionunits}
The HW Conversion Units transform operands between the CPU's binary layout and the layout required by the selected number representation.
A naive design would convert every input from binary before each offloaded loop and every output back to binary after it.
PolyPUM instead converts data only when necessary.
After a loop executes, the HW Conversion Units convert the output convert range of each output to binary and keep the rest of the output in its PUD layout, setting the \texttt{is\_converted} bit of its pages.
Data that both the CPU and the next offloaded loop read is converted to a binary copy and also kept.
Before the next loop executes, the HW Conversion Units check the \texttt{is\_converted} bits of the page lists: (1) if the representation changes the data is converted or (2) if the representation stays the same the data stays in the PUD layout.
All new inputs are converted from binary.
For each input that requires conversion, the HW Conversion Units gather its cache lines from the cache hierarchy and DRAM, convert them into the layout of the selected representation and operand width, and write them into the target subarrays.
Therefore, a conversion occurs only at a boundary between CPU and PUD execution, or when two consecutive offloaded loops that share data use different representations.

\head{HW Configurations}\label{sec:PolyPUM:hwconfigs}
Table~\ref{tab:number_systems:conv_breakdown} reports the latency, area, and power of the HW Conversion Units of every representation.
We scale the area and power of our 45~nm synthesis results (\S\ref{sec:methodology:conversion}) to the 10~nm process of our CPU (Intel~i9-14900K) with DeepScaleTool~\cite{sarangi2021deepscale}, and report them as a percentage of the CPU's die area and base power.
A full configuration, \emph{HW~FULL}, that includes a unit for every representation occupies only 0.04\% of the CPU's die area and consumes at most 1.8\% of its power while converting. %
We also evaluate partial configurations, \emph{HW~TOP-$k$}, that include units for the $k$ representations that PolyPUM selects most often (the rest of the representations use SW conversion): BSB (TOP-1), BSB and RNS-LM (TOP-2), and BSB, RNS-LM, and CS2 (TOP-3), which occupy 0.002\%, 0.005\%, and 0.008\% of the CPU's die area, respectively (\S\ref{sec:evaluation:conversion}).

\begin{table}[H]
\centering
\scriptsize

\caption{HW Conversion Unit overheads. \textbf{TO} converts binary to the representation's layout and \textbf{FROM} converts it back (ns/value). \textbf{Area} and \textbf{Power} are the combined (TO+FROM) area and peak power as a percentage of the i9-14900K's die area and power, scaled to 10~nm~\cite{sarangi2021deepscale}.}
\label{tab:number_systems:conv_breakdown}
\setlength{\tabcolsep}{2.5pt}
\begin{tabular*}{\columnwidth}{@{\extracolsep{\fill}} l r r r r r r r r}
\toprule
 & \textbf{BSB} & \textbf{BPB} & \textbf{CS2} & \textbf{CS8} & \textbf{PVR-K2} & \textbf{RNS-LM} & \textbf{RNS-DI} & \textbf{LNS-EX} \\
\midrule
\textbf{TO (ns)}    & 0.42  & 0.00  & 0.73  & 0.52  & 0.57  & 0.47  & 0.63  & 0.93  \\
\textbf{FROM (ns)}  & 0.42  & 0.00  & 0.73  & 0.52  & 1.35  & 0.47  & 0.47  & 1.23  \\
\textbf{Area (\%)}  & 0.002 & 0.000 & 0.003 & 0.002 & 0.005 & 0.003 & 0.003 & 0.020 \\
\textbf{Power (\%)} & 0.05  & 0.00  & 0.07  & 0.06  & 0.26  & 0.13  & 0.13  & 1.07  \\
\bottomrule
\end{tabular*}
\end{table}
\subsection{Discussion}
\label{sec:PolyPUM:discussion}

\head{Generality}
\label{sec:PolyPUM:generality}
Although we evaluate PolyPUM on DRAM, its framework is not DRAM-specific.
PolyPUM relies on only two substrate properties: (1) a bit-serial execution model and (2) per-representation operation, conversion, and parallelism costs that feed its cost model.
Both can be generalized to other processing-using-memory substrates.
The same bit-serial execution model has been demonstrated in SRAM~\cite{eckert2018neural,dualitycache,si2019dual}, ReRAM~\cite{magic_2014,stateful_imply_2010,imani2019floatpim}, and other non-volatile memories~\cite{spintronic_cram_2019,stt_cim_2018}.
Similarly, all operations for each representation decompose into the same primitives on any bit-serial substrate.
Also, PolyPUM is orthogonal to the DRAM PUD substrate: a substrate that lowers the cost of each operation~\cite{xin2020elp2im} or increases the number of values processed in parallel, changes only the command counts and the parallelism $P_r$ in PolyPUM's cost model (\S\ref{sec:PolyPUM:heuristic}).
Porting PolyPUM to a different technology or substrate requires re-calculating the per-representation latencies and conversion costs.
We focus on DRAM because it is the most widely studied PUD substrate.

\head{Limitations}
\label{sec:PolyPUM:limitations}
PolyPUM inherits the SIMD-style execution model of prior PUD systems~\cite{hajinazarsimdram,mimdramextended}, which leads to two limitations.
First, PolyPUM offloads only loops that are vectorizable under this model. Loops with indirect accesses or loop-carried dependences remain on the CPU.
Second, PolyPUM targets integer and fixed-point operations so floating-point arithmetic is outside the scope of the evaluated representations.

\section{Evaluation Methodology}
\label{sec:methodology}

We evaluate PolyPUM with an extended version of Ramulator~2.0~\cite{luo2023ramulator2} that supports PUD commands. We model three DRAM devices (DDR4~\cite{standard2012jesd79}, DDR5~\cite{jedec2024ddr5c}, and HBM3~\cite{jedec2022hbm3}) and compare PolyPUM against four state-of-the-art PUD designs, a real CPU, and a real GPU. Table~\ref{tab:system_config} lists the evaluated systems.

\begin{table}[H]
\centering
\scriptsize
\setlength{\tabcolsep}{3pt}

\caption{Evaluated system configurations.}
\label{tab:system_config}
\begin{tabular}{@{}c p{0.72\columnwidth}@{}}
\toprule
\begin{tabular}[t]{@{}c@{}}\textbf{CPU}\\ i9-14900K\end{tabular} &
x86, 24 cores, OoO, 6.0\,GHz; \textit{L1D/L1I:} 48/32\,kB; \textit{L2:} 2\,MB; \textit{L3:} 36\,MB; \textit{Main Memory:} 32\,GB DDR5-4800 \\
\midrule
\begin{tabular}[t]{@{}c@{}}\textbf{GPU}\\ Radeon R9700\end{tabular} &
64 compute units, 2.35\,GHz; \textit{L2:} 8\,MB; \textit{L3:} 64\,MB; \newline \textit{Main Memory:} 32\,GB GDDR6 \\
\midrule
\begin{tabular}[t]{@{}c@{}}\textbf{SIMDRAM}~\cite{hajinazarsimdram}\\ \textbf{PRADA}~\cite{shin2024processing}\\ \textbf{ELP2IM}~\cite{xin2020elp2im}\\ \textbf{\textit{Proteus}}~\cite{proteusextended}\\ \textbf{\textit{\& PolyPUM}}\end{tabular} &
Ramulator~2.0~\cite{luo2023ramulator2}; \textit{LLC:} 2\,MB, 8-way; \textit{MC:} FR-FCFS~\cite{rixner2000memory}, closed-row; \textit{Main Memory:} DDR4-2400 (1\,ch, 16 banks), DDR5-6400 (2\,ch, 64 banks), HBM3 6.4\,Gbps (16\,ch, 512 banks); 8 subarrays per bank for PUD~\cite{kim2012case} \\
\bottomrule
\end{tabular}
\end{table}

\head{PUD Execution}
\label{sec:methodology:pud_cost}
\label{sec:methodology:performance}
For every offloadable loop, we create a majority-inverter graph of MAJ and NOT gates (\sect{\ref{sec:background:PUD}}). We verify every graph bit-exactly against the original loop on 512 random inputs and discard representations that are not exact. The simulator executes the graph's AAP and AP commands~\cite{hajinazarsimdram} on all banks and 8 subarrays per bank, so the loop latency includes the DRAM timing constraints, command-bus contention, and refresh of the device.

\head{Dynamic Bit Precision}
\label{sec:methodology:dbp}
All PUD designs, including PolyPUM, use dynamic bit precision: each loop operates at the narrowest width (4, 8, 16, or 32 bits). We build and verify every MAJ graph at every width.
{}

\head{State-of-the-Art PUD Substrates}
\label{sec:methodology:pumconfigs}
We compare PolyPUM against SIMDRAM~\cite{hajinazarsimdram}, PRADA~\cite{shin2024processing}, ELP2IM~\cite{xin2020elp2im}, and \textit{Proteus}~\cite{proteusextended}. SIMDRAM, PRADA, and ELP2IM execute the same verified MAJ graph of each loop as PolyPUM. \textit{Proteus} executes the loop's operations with its own library of bit-serial and bit-parallel \textmu Programs and its own dynamic bit-precision engine. We give \textit{Proteus} the same total number of subarrays as the other substrates. The prior designs store data in BSB, so we charge their layout conversion with the BSB hardware unit and, as for PolyPUM, convert only the values that are not already in the PUD layout.

\head{Conversion}
\label{sec:methodology:conversion}
We implement two RTL conversion units per representation (from binary to the representation's layout and back) and synthesize them with OpenROAD~\cite{openroad2019} and the Nangate45~\cite{nangate45} standard-cell library. Each unit converts a block of 64 32-bit values and is verified for a bit-exact round trip. The units are placed in the memory controller. Table~\ref{tab:number_systems:conv_breakdown} reports their area, power, and per-value latency. Unless stated otherwise, every design has the units for all its representations. We measure the per-value latency of software conversion with a conversion kernel per representation on one core of an i9-14900K. BPB uses the binary layout and needs no conversion.

\head{Real Systems}
We measure the CPU baseline on the i9-14900K~\cite{intel14900k} by timing every offloadable loop and the whole program pinned to a single core. For Best CPU, we parallelize each offloadable loop with an OpenMP~\cite{dagum1998openmp} \texttt{parallel for}, keep the rest of the program single-threaded, and measure 1, 2, 4, 8, 16, and 32 threads so that each loop uses its fastest number of threads. For the GPU, we generate a kernel for every offloadable loop from the program source and measure the kernel time on the Radeon R9700~\cite{amd_r9700}. We add the host-device transfers of the values that each kernel needs and that the CPU later reads, using the same residency model as for conversions and the measured transfer bandwidth. GPU + CPU fallback executes each offloadable loop on the GPU or the single-threaded CPU, whichever is faster including transfers.

\head{Energy}
\label{sec:methodology:energy}
We compute PUD energy from each loop's DRAM command counts plus background energy for the channels that execute commands, and the conversion units' synthesized power while they are busy. We measure CPU energy with RAPL~\cite{guide2016intel,hahnel2012measuring} on the i9-14900K. For Best CPU, we measure the CPU's package power at each number of threads with RAPL. We compute GPU energy, including that of the host-device transfers, from the R9700's measured board power, plus the host CPU's idle power.

\head{Area}
\label{sec:methodology:area}
We compute the area of each system as the area of its processing chips. The die of the i9-14900K occupies 257~mm$^2$~\cite{tomshw_raptorlake_die,notebookcheck_14900k}, and the die of the Radeon R9700 (Navi~48) occupies 357~mm$^2$~\cite{tomshw_navi48_die}. Best CPU uses the CPU's die, the GPU and GPU + CPU fallback use both dies, and PolyPUM adds the HW Conversion Units to the CPU's die (Table~\ref{tab:number_systems:conv_breakdown}).

\head{Workloads}
\label{sec:methodology:workloads}
Table~\ref{tab:workloads} lists our workloads: 20 microbenchmarks~\cite{mimdramgithub} and 25 PolyBench~\cite{pouchet2012polybench} kernels. Because PUD performance depends on the number of loop iterations (\sect{\ref{sec:motivation}}), we evaluate every workload at 14 sizes as shown in Table~\ref{tab:workloads}.

\begin{table}[H]
\centering
\scriptsize
\setlength{\tabcolsep}{1.8pt}

\caption{Evaluated workloads.}
\label{tab:workloads}
\begin{tabular}{@{}lll|lll|lll@{}}
\toprule
\multicolumn{9}{@{}l@{}}{\textbf{Microbenchmarks}~\cite{mimdramgithub} (20 kernels, $n$ = 1K--8M elements)} \\
\multicolumn{9}{@{}p{\columnwidth}@{}}{ add, sub, multu (mul), multuconst (mulc), divu (div), abs, min, max, relu, equal (eq), greater (gt), ge, gt0, ge0, and, or, xor (element-wise), andr, orr, xorr (reductions) } \\
\midrule
\multicolumn{9}{@{}l@{}}{\textbf{PolyBench}~\cite{pouchet2012polybench} (25 kernels)} \\
\textbf{Kernel} & \textbf{Abbr.} & \textbf{Size} & \textbf{Kernel} & \textbf{Abbr.} & \textbf{Size} & \textbf{Kernel} & \textbf{Abbr.} & \textbf{Size} \\
3mm & 3mm & 14--720 & fdtd-2d & fdtd & 21--768 & lu & lu & 16--497 \\
adi & adi & 11--343 & floyd & floyd & 23--2.8K & ludcmp & ludc & 15--492 \\
atax & atax & 266--10.5K & gemm & gemm & 21--945 & nussinov & nuss & 44--1.4K \\
cholesky & chol & 16--513 & gemver & gemv & 190--6.1K & seidel-2d & seid & 20--649 \\
corr & corr & 18--2.5K & gramsch & gram & 17--645 & symm & symm & 15--575 \\
cov & cov & 19--668 & heat-3d & heat & 6--120 & syr2k & syr2k & 6--497 \\
deriche & der & 89--5K & jacobi-1d & jac1d & 884--452.5K & syrk & syrk & 17--650 \\
doitgen & doit & 6--207 & jacobi-2d & jac2d & 18--2.8K & trisolv & tris & 259--8.3K \\
durbin & durb & 272--8.7K &  &  &  &  &  &  \\
\bottomrule
\end{tabular}
\end{table}

\section{Evaluation Results}
\label{sec:evaluation}

\subsection{Comparison to State-of-the-Art PUD Designs}
\label{sec:evaluation:sota}

\begin{figure*}[t]
    \centering
    \includegraphics[width=\textwidth]{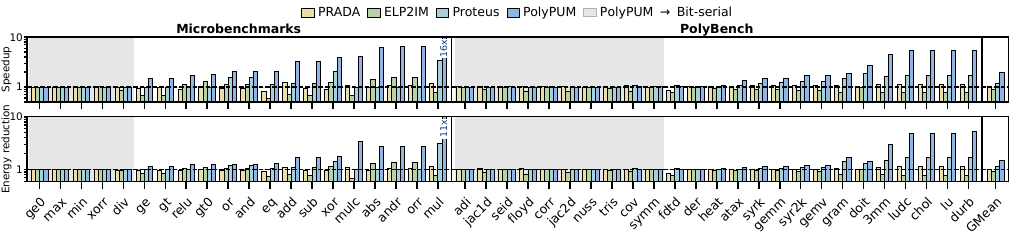}
    \caption{End-to-end speedup (top) and energy reduction (bottom) of PRADA, ELP2IM, Proteus, and PolyPUM over SIMDRAM.}
    \label{fig:eval:sota}
\end{figure*}

We compare PolyPUM with SIMDRAM~\cite{hajinazarsimdram}, PRADA~\cite{shin2024processing}, ELP2IM~\cite{xin2020elp2im}, and \textit{Proteus}~\cite{proteusextended} (\sect{\ref{sec:methodology:pumconfigs}}). To isolate the effect of the PUD design, every design executes every offloadable loop in PUD, uses dynamic bit precision (i.e., each loop operates at the bit width of its values), and pays the same layout conversion cost. Fig.~\ref{fig:eval:sota} reports the end-to-end speedup and energy reduction over SIMDRAM on DDR4.

PolyPUM improves end-to-end performance by 1.94$\times$ on average over SIMDRAM (2.41$\times$ for the microbenchmarks and 1.63$\times$ for PolyBench) and by up to 16$\times$ (mul). PolyPUM outperforms \textit{Proteus}, the best prior design (1.20$\times$ over SIMDRAM), by 1.62$\times$ on average and by up to 6.5$\times$.

In 15 of the 45 workloads (shaded in Fig.~\ref{fig:eval:sota}), PolyPUM selects BSB for every loop and thus has the same performance as SIMDRAM: in 9 of them BSB is the only representation supported (e.g., div, min/max, adi and seid), and in the other 6 it is the fastest of the legal representations (e.g., jac1d and jac2d, where RNS-DI is legal but slower). In these workloads, PRADA (floyd, tris, cov, jac1d, jac2d), ELP2IM (xorr), and \textit{Proteus} (cov, fdtd, seid) outperform PolyPUM by at most 10\%. These improvements are orthogonal to PolyPUM because they change how the MAJ graph is executed, not the representation that is used.

PolyPUM reduces end-to-end energy by 1.52$\times$ over SIMDRAM (1.63$\times$ for the microbenchmarks and 1.44$\times$ for PolyBench) and by 1.34$\times$ over \textit{Proteus}. The energy reduction follows the speedup because PUD energy is dominated by the DRAM commands.

\begin{figure}[H]
    \centering
    \includegraphics[width=\columnwidth]{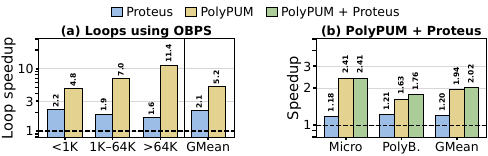}
    \caption{(a) Loop speedup over SIMDRAM (PUD execution time) on the loops where \textit{Proteus} uses OBPS, by iteration count. (b) End-to-end speedup over SIMDRAM.}
    \label{fig:eval:proteus}
\end{figure}

We examine PolyPUM's advantage over \textit{Proteus} in Fig.~\ref{fig:eval:proteus}.
First, PolyPUM does not need a special data layout to benefit from alternative representations.
\textit{Proteus} uses its alternative representation only in its OBPS layout, which places each bit of a value in a different subarray and moves carries between subarrays with LISA copies.
On the loops where \textit{Proteus} selects OBPS, PolyPUM is 2.4$\times$ faster than \textit{Proteus} (5.2$\times$ vs.\ 2.1$\times$ over SIMDRAM), and the gap grows with the loop size (Fig.~\ref{fig:eval:proteus}a).
Second, \textit{Proteus} is complementary to PolyPUM.
To combine the two, we run PolyPUM's representations in \textit{Proteus}' OBPS layout.%
PolyPUM + \textit{Proteus} improves the end-to-end speedup over SIMDRAM to 2.02$\times$, above both PolyPUM (1.94$\times$) and \textit{Proteus} (1.20$\times$) (Fig.~\ref{fig:eval:proteus}b).

\subsection{Sensitivity to the Loop Size}
\label{sec:evaluation:size}

\begin{figure}[H]
    \centering
    \includegraphics[width=\columnwidth]{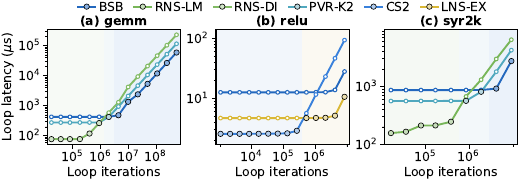}
    \caption{PUD latency of three loops across different loop sizes on DDR4.}
    \label{fig:eval:size}
\end{figure}

The fastest representation of a loop depends on the loop's size. Fig.~\ref{fig:eval:size} shows the PUD latency of three loops across their sizes on DDR4. The latency of a representation stays nearly constant until the loop makes use of all the parallelism and then grows linearly with the number of iterations. Representations that need fewer commands per operation but more columns per value (RNS-LM, RNS-DI, CS2) are the fastest for small loops, but they make use of the parallelism for fewer iterations and fall behind the representations that use fewer columns per value (BSB, LNS-EX) for large loops. PolyPUM captures this diversity with the rules table (Fig.~\ref{fig:compiler:tables}).

\subsection{Comparison to the CPU and GPU}
\label{sec:evaluation:cpu}

\begin{figure}[H]
    \centering
    \includegraphics[width=\columnwidth]{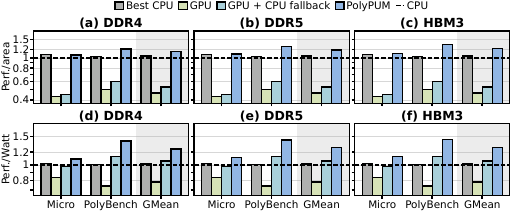}
    \caption{End-to-end performance per area (top) and performance per Watt (bottom) of Best CPU, the GPU, GPU + CPU fallback, and PolyPUM on DDR4, DDR5, and HBM3, normalized to the single-threaded CPU.}
    \label{fig:eval:cpudevices}
\end{figure}

We compare PolyPUM on DDR4 with the CPU and GPU baselines (Table~\ref{tab:system_config}). PolyPUM selects, for every offloadable loop, whether to execute it on the CPU or in PUD and in which representation. The GPU executes every offloadable loop. We also evaluate two stronger baselines: \emph{Best CPU} executes each offloadable loop with its fastest number of threads (one to 32), and \emph{GPU + CPU fallback} executes each offloadable loop on the faster of the GPU and the single-threaded CPU. In every configuration, the rest of the program executes on the single-threaded CPU. Fig.~\ref{fig:eval:cpudevices} reports the end-to-end performance per area (top) and performance per Watt (bottom) of each system, normalized to the single-threaded CPU, on DDR4, DDR5, and HBM3, averaged over all sizes of each workload (\S\ref{sec:methodology:area}).

\head{Performance per Area}
Fig.~\ref{fig:eval:cpudevices}a shows that PolyPUM provides the highest performance per area of all evaluated systems on DDR4, on average across all workloads. We make two observations.
First, PolyPUM provides 1.15$\times$ the performance per area of the CPU (1.07$\times$ for the microbenchmarks and 1.22$\times$ for PolyBench), whereas Best CPU provides 1.05$\times$ and matches PolyPUM only on the microbenchmarks (1.07$\times$).
Second, the GPU and GPU + CPU fallback provide \emph{lower} performance per area than the CPU (0.47$\times$ and 0.53$\times$, respectively), so PolyPUM provides 2.46$\times$ and 2.16$\times$ their performance per area.
The reason is that PolyPUM adds only the HW Conversion Units to the CPU (0.04\% of the CPU's die area, \S\ref{sec:PolyPUM:hwconfigs}), whereas the GPU uses a chip that is 1.39$\times$ larger than the CPU's die.

\head{Performance per Watt}
Fig.~\ref{fig:eval:cpudevices}d shows that PolyPUM also provides the highest performance per Watt of all evaluated systems on DDR4. We make two observations.
First, PolyPUM provides 1.25$\times$ the performance per Watt of the CPU (1.09$\times$ for the microbenchmarks and 1.41$\times$ for PolyBench), whereas Best CPU provides only 1.01$\times$, because the CPU's power grows with the number of threads.
Second, the GPU provides only 0.78$\times$ the performance per Watt of the CPU, because the offloadable loops are \inum{1} not suitable for GPU execution (e.g., small loops invoked many times) or \inum{2} not optimized for GPU execution. GPU + CPU fallback provides 1.06$\times$, because it executes such loops on the CPU.
As a result, PolyPUM provides 1.60$\times$ and 1.19$\times$ the performance per Watt of the GPU and GPU + CPU fallback, respectively.

PolyPUM's benefit over the CPU grows with the number of subarrays that the device can compute in, whereas the CPU and GPU baselines stay the same.
PolyPUM provides 1.19$\times$ and 1.23$\times$ the performance per area of the CPU on DDR5 and HBM3, respectively, and 1.28$\times$ and 1.29$\times$ its performance per Watt.
We conclude that PolyPUM provides the highest performance per area and the highest performance per Watt of all evaluated systems on every memory device.

\subsection{Breakdown of PolyPUM’s Benefits}
\label{sec:evaluation:ablation}

\begin{figure}[H]
    \centering
    \includegraphics[width=\columnwidth]{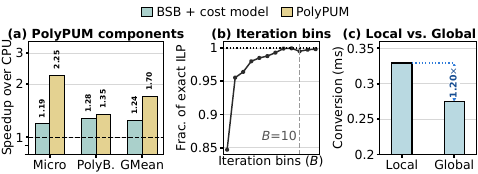}
    \caption{(a) Speedup over the CPU of BSB with the PolyPUM'S CPU cost model and of PolyPUM. (b) Speedup over the CPU as a fraction of the exact ILP's speedup. (c) Conversion latency of \texttt{cholesky} with local and global representation selection.}
    \label{fig:eval:ablation}
\end{figure}

Fig.~\ref{fig:eval:ablation}a separates the two sources of PolyPUM's benefit on DDR4: the speedup over the CPU for the offloadable loops, averaged over all the sizes of each workload. Offloading loops in PUD with BSB as the only representation using PolyPUM's cost model, improves performance by 1.24$\times$. PolyPUM uses the same cost model and adds the eight representations, improving performance by 1.70$\times$. The representations alone contribute 1.37$\times$. They contribute most because they make low-iteration loops profitable to offload.

Fig.~\ref{fig:eval:ablation}b shows the speedup of PolyPUM over the CPU on the offloadable loops for different $B$ iteration bins per loop against an exact-ILP selection. A single bin achieves 85\% of the exact ILP's speedup because the best representation depends on the loop's iterations. Two bins already achieve 96\%, and $B{=}10$, which we use in our evaluation, achieves 99.5\% (and is within 0.18\% of the exact ILP's whole-program execution time, \sect{\ref{sec:PolyPUM:tables}}).

Fig.~\ref{fig:eval:ablation}c shows why PolyPUM selects the representations of all loops jointly. In \texttt{cholesky}, a local (per-loop) decision executes loop L2 in BPB, so the data it shares with loop L1 (BSB) must be converted between the two loops. The global ILP instead executes L2 in BSB, so the shared data stays in the same layout and the conversion latency decreases by 1.20$\times$.

\subsection{HW Conversion Units}
\label{sec:evaluation:conversion}

\begin{figure}[H]
    \centering
    \includegraphics[width=\columnwidth]{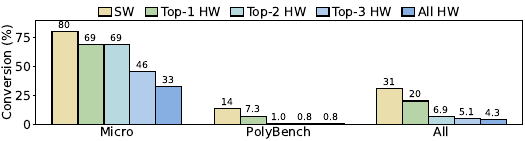}
    \caption{Fraction of PUD time spent in conversion on DDR4.}
    \label{fig:eval:conversion}
\end{figure}

Fig.~\ref{fig:eval:conversion} shows the fraction of PUD time spent in conversion on DDR4.
Software conversion takes 31\% of PUD time (80\% for the microbenchmarks and 14\% for PolyBench), and the hardware conversion units reduce it to 4.3\%.
TOP-3 (BSB, RNS-LM, CS2) reduces it to 5.1\%, close to All HW's 4.3\%, with a fifth of its area. %

\section{Related Work}
\label{sec:related}

\head{Processing-Using-Memory Baselines}
Seshadri et al.~\cite{seshadri2017ambit} introduce a logically-complete set of primitives, by performing analog computation in-DRAM.
Hajinazar et al~\cite{hajinazarsimdram} propose an end-to-end framework that implements complex operations.
PolyPUM uses both works as its baseline PUD substrate.

\head{Processing-Using-Memory Substrates}
Oliveira et al.~\cite{proteusextended} introduce a data-aware PUD runtime that dynamically adjusts bit-precision and adopts a new data layout to eliminate carry propagation.
Kim et al.~\cite{kim2012case} exploit subarray-level parallelism by overlapping activation and precharge latencies across subarrays.
Shin et al.~\cite{shin2024processing} propose Sequential Row Activation (SRA) and new sense-amplifier states to implement PUD with minimal hardware modifications.
In PolyPUM, we model SALP's MASA mechanism and PRADA's efficient operation sequences as substrate configurations.
Oliveira et al.~\cite{mimdramextended} enable a MIMD execution model within each DRAM subarray.
MIMDRAM is orthogonal to our study and is not implemented in our evaluation.
Chang et al.~\cite{chang2016low} (LISA) link neighboring subarrays with isolation transistors to copy rows between subarrays at low latency, which \textit{Proteus}' OBPS layout uses to move carries between subarrays.

\head{Number Representations in PUD}
Salamat et al.~\cite{salamat2018rnsnet} (RNSnet) use RNS to map neural network MAC operations to in-memory additions.
Angizi et al.~\cite{angizi2021prims} (PRIMS) develop a framework that combines PIM with RNS arithmetic for MAC-based application acceleration.
Li et al.~\cite{li2018scope} (SCOPE) represent values as stochastic bit streams so that multiplication becomes a bitwise operation in DRAM, at the cost of precision.
Ferreira et al.~\cite{ferreira2022pluto} (pLUTo) and Deng et al.~\cite{deng2019lacc} (LAcc) replace arithmetic with lookup tables stored and queried in DRAM, for general operations and CNN multiplications, respectively.
Unlike RNSnet and PRIMS, which target domain-specific workloads, PolyPUM is a general-purpose framework evaluated across 45 workloads.

\head{Compilers for Bit-Serial In-Memory Computing}
Peng et al.~\cite{peng2023chopper} (CHOPPER) compile high-level code into optimized bit-serial PUD programs, but use a single (binary) representation for all operations.

\section{Conclusion}

In this work we propose PolyPUM, a hardware-software framework that automatically selects which loops to offload to PUD and the best number representation for each.
PolyPUM (1) estimates each loop's cost in every representation with a cost model, (2) selects the representations of all loops jointly, so that loops sharing data avoid conversions, and (3) reduces the remaining conversion cost with low-cost hardware conversion units.
We study PolyPUM using eight number representations, two of which we are the first to map onto and evaluate for PUD systems.
PolyPUM improves end-to-end performance by 1.62$\times$ and reduces energy by 1.34$\times$ over the state-of-the-art Proteus. PolyPUM provides 1.15$\times$ the performance per area and 1.25$\times$ the performance per Watt of the CPU end to end, and 2.46$\times$ and 1.60$\times$ those of the GPU, respectively.

\section*{Acknowledgments}
We thank the members of the SAFARI Research Group for their constructive feedback and for providing a stimulating, intellectual, and scientific environment. We acknowledge the generous gift funding provided by our industrial partners (especially Google, Huawei, Intel, Microsoft), which has been instrumental in enabling the research we have been conducting on Processing-in-Memory, in particular, and memory systems in general. This work was in part supported by the Google Security and Privacy Research Award and the Microsoft Swiss Joint Research Center.

\balance
\bibliographystyle{IEEEtran}
\bibliography{refs}

\end{document}